\documentclass[10pt]{iopart}

\usepackage{iopams}

\usepackage[superscript,biblabel]{cite}
\usepackage[hypertexnames=false]{hyperref}
\hypersetup{
    colorlinks=true,
    citecolor=blue,
    linkcolor=blue,
    filecolor=magenta,      
    urlcolor=cyan,
}
\usepackage[normalem]{ulem}
\usepackage[toc,page]{appendix}
\usepackage[utf8]{inputenc}
\usepackage[T1]{fontenc}
\usepackage{lmodern}
\usepackage[english]{babel}
\usepackage{color}
\usepackage{graphicx}
\usepackage{float}
\usepackage{array}
\usepackage{bm}
\usepackage{footnote}
\usepackage{gensymb}
\usepackage[symbol]{footmisc}
\usepackage{makecell}
\makeatletter
\expandafter\let\csname equation*\endcsname\relax
\expandafter\let\csname endequation*\endcsname\relax
\makeatother
\usepackage{amsmath}

\newcolumntype{C}[1]{>{\centering\arraybackslash$}p{#1}<{$}}

\usepackage[heightrounded]{geometry}

\newcommand{\figorbox}[2]{\includegraphics[#1]{#2}}

\begin{document}

\title[]{Self-Consistent Three-Dimensional RF--Plasma Reconstruction of Helicon Discharges in Proto-MPEX}

\author{
Atul~Kumar$^{1}$,
Benjamin~Dudson$^{2}$,
Wouter~Tierens$^{1}$,
Juan~Caneses-Marin$^{1,3}$,
Jake Nichols$^1$,
Gary~Staebler$^{1}$
}

\address{$^{1}$Oak Ridge National Laboratory, Oak Ridge, Tennessee 37831, USA}

\address{$^{2}$Lawrence Livermore National Laboratory, Livermore, California 94550, USA}

\address{$^{3}$CompX, Del Mar, California 92014, USA}

\ead{kumara@ornl.gov}


\begin{abstract}
Predicting plasma generation and plasma-facing-component (PFC) heat loading
in high-power helicon sources requires self-consistent treatment of RF-wave
propagation, plasma transport, and sheath-mediated surface interaction. We
reconstruct Proto-MPEX helicon plasmas in three dimensions by iteratively
coupling the COMSOL full-wave solver with HERMES-3 within the STRIPE
(\textit{Simulated Transport of RF Impurity Production and Emission})
framework. For a prescribed 16~kW of effective collisionally absorbed power,
the RF field, plasma dielectric, and transport solution converge within four
coupled iterations. The reconstructed density reproduces the order of magnitude
and principal radial variation measured by a double Langmuir probe (DLP); the
central electron temperature is underpredicted by a factor of about 1.5. The
dense HERMES edge plasma implies that more than 90\% of the window load is
thermal-sheath driven, consistent with the strongest measured infrared (IR)
hotspots lying near the $\psi_N$ minima rather than at the largest RF-sheath
voltages. The peak-normalized model reproduces the configuration-dependent
redistribution of window heating, though not individual hotspot positions or
widths. From the window-limited (WL) to the limiter-limited (LL)
configuration, the measured window load falls by about 33\% and the HERMES
penalty-region PFC load by 74\% (2.36 to 0.61~kW), while axial power continues
to favor the upstream dump over the target. Time-dependent solutions show
coherent low-order structures, $|m|=2$ near 4~kHz in WL and $|m|=1$ near
0.9~kHz in LL, whose phase velocities vary radially and are inconsistent with
rigid rotation. Heuristic time scales analyses indicate that impurity transit to the target
is comparable to the turbulence period, implying non-axisymmetric impurity
deposition. The results provide three-dimensional, time-dependent
backgrounds for sheath, sputtering, and impurity-transport modeling for MPEX.
\end{abstract}

\vspace{2pc}
\ioptwocol
%
  \section{Introduction}
  \label{sec:introduction}

  High-power steady-state linear plasma devices are essential for
  developing and qualifying plasma-facing components (PFCs) for future
  magnetic-confinement fusion reactors. The Material Plasma Exposure
  eXperiment (MPEX) \cite{rapp2020,Lau_2023,Kumar_2023}, under
  development at Oak Ridge National Laboratory (ORNL), is designed to
  produce ion fluxes approaching \(10^{25}~\mathrm{m^{-2}s^{-1}}\) and
  integrated fluences exceeding \(10^{31}~\mathrm{m^{-2}}\). MPEX
  combines a high-density helicon source (up to 200~kW at 13.56~MHz),
  electron cyclotron heating (ECH) through Electron Bernstein Waves (EBW) up to
  400~kW at $70/105$~GHz, and ion cyclotron heating (ICH) up to 400~kW at 4--9~MHz. These
  systems will generate fusion-relevant divertor plasmas spanning
  attached, high-recycling, and detached regimes. Reliable operation
  therefore requires predictive understanding of RF coupling, plasma
  generation, transport, and PFC loading.
  \footnotetext{This manuscript has been authored by UT-Battelle, LLC,
  under Contract No.~DE-AC05-00OR22725 with the U.S. Department of
  Energy (DOE). The U.S. Government retains and the publisher, by
  accepting the article for publication, acknowledges that the U.S.
  Government retains a nonexclusive, paid-up, irrevocable, worldwide
  license to publish or reproduce the published form of this manuscript,
  or allow others to do so, for U.S. Government purposes. DOE will
  provide public access to these results in accordance with the DOE
  Public Access Plan
  (http://energy.gov/downloads/doe-public-access-plan). This work was
  performed in part under the auspices of the U.S. Department of Energy
  by Lawrence Livermore National Laboratory under Contract
  No.~DE-AC52-07NA27344.}

  Helicon discharges efficiently generate high-density plasmas
  \cite{Chen:1997,Arnush:1998,Kline:2002} and are used in laboratory
  experiments, plasma processing, electric propulsion, and
  plasma--material interaction (PMI) facilities
  \cite{Barada:2012,Buttenschoen_2018,Pinsker_2024,Charles:2008,
  ChangDiaz2018_VASIMR,Thakur:2021,Dhamale:2024,Rapp:2024}. In MPEX, the
  helicon source creates the background plasma that auxiliary RF systems
  subsequently heat, so predicting RF power deposition and transport is
  necessary to maximize plasma production while limiting localized heating
  and impurity generation.

  Helicon-window heating on Proto-MPEX is intrinsically three-dimensional
  despite the nominally axisymmetric geometry: IR thermography shows
  localized hotspots whose distribution changes with magnetic topology
  \cite{Goulding:2017,Caneses:2021,Tierens:2026}. In window-limited (WL)
  operation the last uninterrupted flux surface (LUFS) intersects the
  dielectric window; in limiter-limited (LL) operation a limiter terminates
  the LUFS downstream. The two cases considered here have nearly equal
  measured peak window heat flux, so they differ mainly in morphology.

  Early models explained Proto-MPEX operation through fast-wave helicon modes
  and their interaction with the Trivelpiece--Gould (TG) slow wave
  \cite{Piotrowicz:2018a,Piotrowicz:2018:PoP,Islam:2023}: efficient plasma
  production was associated with fast-wave eigenmodes and a transition from
  edge- to core-dominated deposition, and edge heating with propagating TG
  waves. Three-dimensional COMSOL calculations
  \cite{COMSOL_Multiphysics,Tierens:2026} revised this picture. The realistic
  antenna excites several azimuthal harmonics, giving non-axisymmetric fields
  and edge-localized absorption, and measured edge densities
  (\(n_e\gtrsim10^{17}\)--\(10^{18}~\mathrm{m^{-3}}\)) place the antenna
  region in the evanescent-slow-wave regime, which excludes propagating TG
  waves as the cause of edge heating. Absorption is instead set by collisional
  damping through the anti-Hermitian part of the cold-plasma dielectric tensor
  together with the antenna spectrum.

  These calculations prescribed the plasma background, whereas RF absorption
  depends on the plasma dielectric and the plasma responds through ionization,
  transport, and energy balance. Axisymmetric COMSOL \(\rightarrow\) SOLPS
  reconstructions \cite{Rapp:2019,Islam:2023} used in past cannot accurately represent the
  three-dimensional generation and transport driven by localized absorption.
  Predictive modeling therefore requires self-consistent evolution of the RF
  field and plasma.

  Here we reconstruct the Proto-MPEX helicon RF field and plasma in three
  dimensions by iteratively coupling COMSOL with the HERMES-3 transport code
  \cite{hermes:2023} within STRIPE (\textit{Simulated Transport of RF
  Impurity Production and Emission}). COMSOL calculates collisional absorption
  from the evolving plasma dielectric; HERMES evolves the density,
  temperature, pressure, flow, and transport under the updated RF source. The
  reconstructed plasma is compared with {double Langmuir probe (DLP)}
  measurements and used to predict the heat-transport pathways, the window
  heat-flux topology compared with IR thermography for WL and LL, and the
  redistribution of plasma energy to the upstream dump and downstream target.
  Convergence of the coupled solution does not imply closure of the
  experimental wall-energy balance: the comparison separates the transport
  topology captured here from the near-wall physics needed for quantitative
  heat-load prediction. The resulting states nevertheless serve as
  self-consistent backgrounds for RF-sheath, sputtering, impurity-transport,
  and broader PMI calculations within STRIPE.

  Ongoing experiments on Proto-Lite\cite{Larson2026MPEXResearchPlan,
  Biewer:2026, KumarProtoLite2026}, a shorter version of Proto-MPEX with a helicon-only
  configuration and synchronized plasma and surface heat-flux diagnostics,
  provide the next validation step. Together with the present framework they
  form the helicon-physics basis for predictive PMI modeling and
  physics-informed digital twins for MPEX\cite{Staebler2026_MPEX_AIDigitalTwin}.

  Section~\ref{sec:experiment} describes the discharges and diagnostics,
  Section~\ref{sec:model} the models and their coupling,
  Section~\ref{sec:results} the reconstructed plasma states and the DLP
  comparison, Section~\ref{sec:window_heat} the window and boundary heat
  loads, and Section~\ref{sec:dynamics} the target-plane fluctuations and the RF mode evolution and handedness. Section~\ref{sec:discussion} discusses the implications, including impurity transport, and Section~\ref{sec:summary} gives the conclusions.

  \section{Proto-MPEX Experimental Configuration and Diagnostics}
  \label{sec:experiment}

  The modeling work of this paper is evaluated against measurements from Proto-MPEX
  \cite{Caneses:2021}, the physics prototype of MPEX. Proto-MPEX used a
  13.56~MHz right-handed helicon antenna delivering up to 170~kW to produce
  high-density deuterium plasmas. EBW-ECH and ICH systems extend the
  accessible conditions, but only helicon operation is considered here to
  isolate RF--plasma coupling.

\begin{figure}
  \centering
  \includegraphics[width=\linewidth]{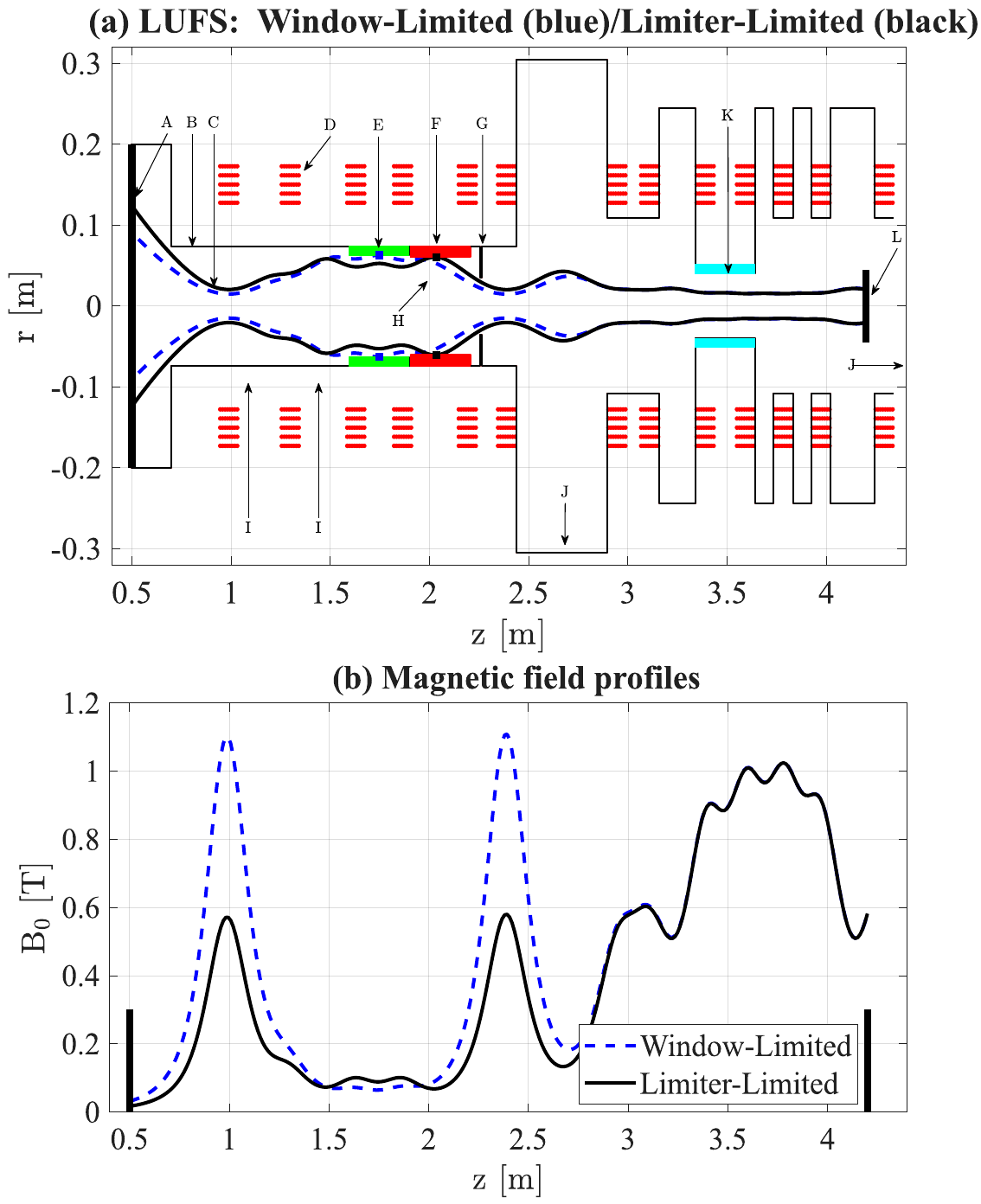}
  \caption{
  Proto-MPEX geometry and magnetic configurations. (a) Experimental flux
  mapping for the WL (blue dashed, shot \#28308) and
  LL (black solid, shot \#29128) cases. Labels identify
  (A) dump plate, (B) vacuum vessel, (C) LUFS, (D) magnetic coils,
  (E) helicon dielectric window, (F) cylindrical limiter, (G) skimmer,
  (H) limiter strike point, (I) gas injection ports, (J) turbomolecular
  pumps, (K) ion-cyclotron-range-of-frequencies (ICRF) dielectric window,
  and (L) target plate. (b) On-axis
  magnetic fields reconstructed from the experimental coil currents.
  }
  \label{fig:geometry}
  \end{figure}

  Figure~\ref{fig:geometry} shows the device geometry and the two
  magnetic configurations. Panel (a) identifies the principal PFCs and magnetic
  flux tube mapping, while panel (b) compares the reconstructed on-axis
  magnetic fields. Both equilibria are reconstructed from measured coil
  currents and used directly in COMSOL and HERMES. Plasma-pressure
  corrections are neglected, so the HERMES grids use the vacuum-field,
  or zero-\(\beta\), approximation.

  Two discharges with different window IR patterns are considered: WL (shot
  \#28308), in which the LUFS intersects the helicon dielectric window, and LL
  (shot \#29128), in which a cylindrical limiter intercepts the LUFS before the
  window and changes the magnetic connection between the RF-heated plasma and
  the dielectric. The helicon-source geometry is the same, but the cases are
  not a controlled topology scan: as Table~\ref{tab:operating} shows, the
  on-axis field at the antenna differs by a factor of about 1.4 (0.064 versus
  0.090~T), the mirror ratio changes from 17.2 to 6.22, and the injected powers
  are 132 and 142~kW. Differences between the discharges therefore cannot be
  attributed uniquely to LUFS termination.

  IR thermography provides an approximately \(360^\circ\) reconstruction of
  the window heat flux over \(z\approx1.6\)--1.9~m, with measured peaks of
  0.637~MW\,m$^{-2}$ in WL and 0.657~MW\,m$^{-2}$ in LL. The DLP measures
  electron density and temperature at \(z=1.20\)~m with an estimated radial
  position uncertainty of \(\pm5\)~mm. Because the IR and DLP data come from
  different campaigns, the comparisons constrain selected features but are not
  a shot-matched, point-by-point validation of one plasma state.

  \begin{table}
  \caption{\label{tab:operating}
  Operating points of the Proto-MPEX validation discharges. \(B_0\) is
  the on-axis field at the antenna midplane, where the field has a local
  minimum between adjacent coil peaks. Both simulations use
  \(Q_{\mathrm{RF}}=16\)~kW of effective collisionally absorbed
  plasma-heating power.
  }
  \begin{indented}
  \item[]\begin{tabular}{@{}>{\raggedright\arraybackslash}p{3.15cm}cc@{}}
  \br
  Parameter & WL & LL \\
            & (\#28308)      & (\#29128) \\
  \mr
  LUFS termination             & helicon window      & cylindrical limiter \\
  LUFS intersection, \(z\)     & 1.745 m             & 2.034 m \\
  \(B_0\) at antenna midplane  & 0.064 T             & 0.090 T \\
  Helicon mirror ratio, \(R_{\rm m}\) & 17.2         & 6.22 \\
  Helicon frequency            & 13.56 MHz           & 13.56 MHz \\
  Injected RF power            & 132 kW              & 142 kW \\
  Modeled plasma-heating power & 16 kW               & 16 kW \\
  Working gas                  & D$_2$               & D$_2$ \\
  \br
  \end{tabular}
  \end{indented}
  \end{table}

 The 16~kW source is an estimate of the effective collisionally absorbed
power available for plasma heating, not the measured RF power injected into
the antenna. Previous Proto-MPEX power accounting found about
$25.2\pm5.0$~kW on the AlN (aluminum nitride) window and $49.2\pm6.8$~kW on
machine surfaces within the helicon region, with up to $90.5\%$ of the input
power accounted for when plasma power transported out of the helicon region
was included \cite{Showers_2018}. The prescribed source therefore represents
only the volumetric plasma-heating component. Using the same value in both
simulations isolates the response of the modeled plasma to the two magnetic
equilibria, but precludes an absolute comparison of the experimental power
partition.

  \section{Self-Consistent RF--Plasma Reconstruction}
  \label{sec:model}

  The Proto-MPEX plasma is reconstructed by iteratively coupling COMSOL
  with HERMES-3. Unlike previous calculations on Proto-MPEX with prescribed backgrounds
  \cite{Tierens:2026,Rapp:2019,Islam:2023}, the RF field, dielectric
  response, and plasma transport evolve toward a common state.

  The reconstruction has four stages. Experimental coil currents define the
  magnetic geometry and material connectivity. COMSOL then evaluates the
  three-dimensional RF field and collisional absorption for a trial plasma
  dielectric. HERMES advances the plasma under that mapped source to a
  statistically stationary state. The resulting density, temperature, and
  collisionality are returned to COMSOL, closing the iteration
  
  \begin{equation}
  \begin{split}
  (n_e,T_e,\nu_e)&\longrightarrow \boldsymbol{\epsilon}
  \longrightarrow (\mathbf E,Q_{\rm RF})\\
  &\longrightarrow \mathrm{HERMES}
  \longrightarrow (n_e,T_e,\nu_e).
  \end{split}
  \label{eq:reconstruction_cycle}
  \end{equation}

  Here \(n_e\), \(T_e\), and \(\nu_e\) are the electron density,
  electron temperature, and effective electron collision frequency;
  \(\boldsymbol{\epsilon}\) is the cold-plasma dielectric tensor,
  \(\mathbf E\) is the RF electric field, and \(Q_{\rm RF}\) is the
  volumetric collisional RF power absorption. 
  
  The comparison with experiment is staged. The DLP comparison first tests
  the reconstructed plasma state, a prerequisite for any wall heat load prediction; the
  IR comparison then tests whether that state, combined with the reduced
  RF-sheath response, explains the window footprint. This separates errors in
  the plasma reconstruction from errors in the wall-plasma/neutral interaction and
  camera-reconstruction models.

\begin{figure}
  \centering
  \includegraphics[width=\linewidth]
  {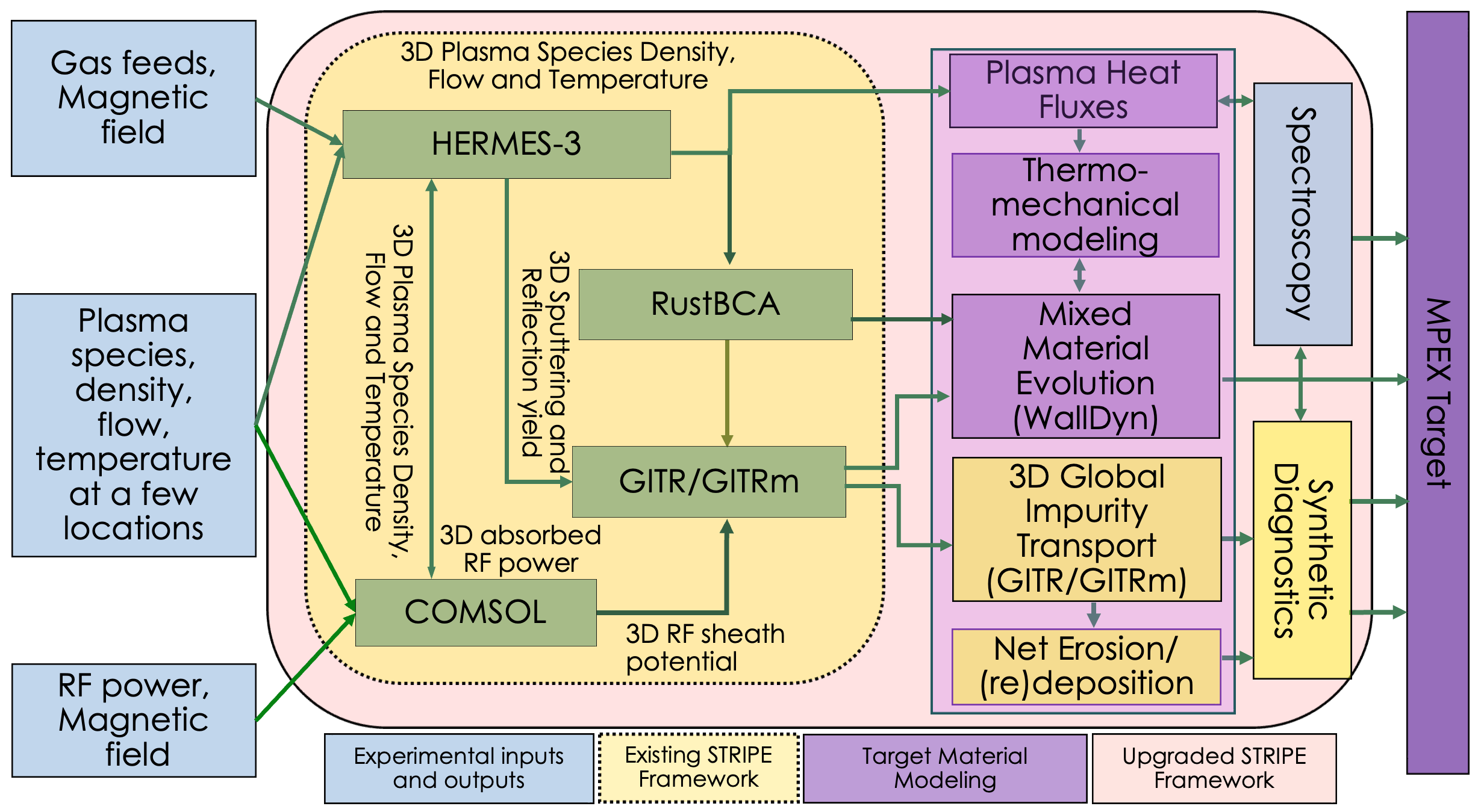}
  \caption{
  STRIPE framework for predictive PMI modeling.
  The present work focuses on the bidirectionally coupled
  COMSOL--HERMES reconstruction, which supplies the plasma background
  for RF-sheath, sputtering (RustBCA), impurity-transport (GITR/GITRm),
  mixed-material (WallDyn), and synthetic-diagnostic calculations.
  }
  \label{fig:stripe_framework}
  \end{figure}

  This model forms the plasma-generation component of STRIPE
  \cite{kumar:2025,kumar_rfppc_2025,Kumar2026_DIIID_Helicon,
  Urbanczyk2026, kumar:2026:ITER} as summarized in
  Fig.~\ref{fig:stripe_framework}. COMSOL calculates the RF field and
  volumetric absorption, while HERMES evolves the density, temperature,
  pressure, parallel flow, and electrostatic potential. The converged
  solution provides the background for RF-sheath, sputtering, impurity,
  mixed-material, and synthetic-diagnostic calculations.

  \subsection{Three-Dimensional RF Model}
  \label{sec:comsol}

\begin{figure}
  \centering
  \includegraphics[width=\columnwidth]
  {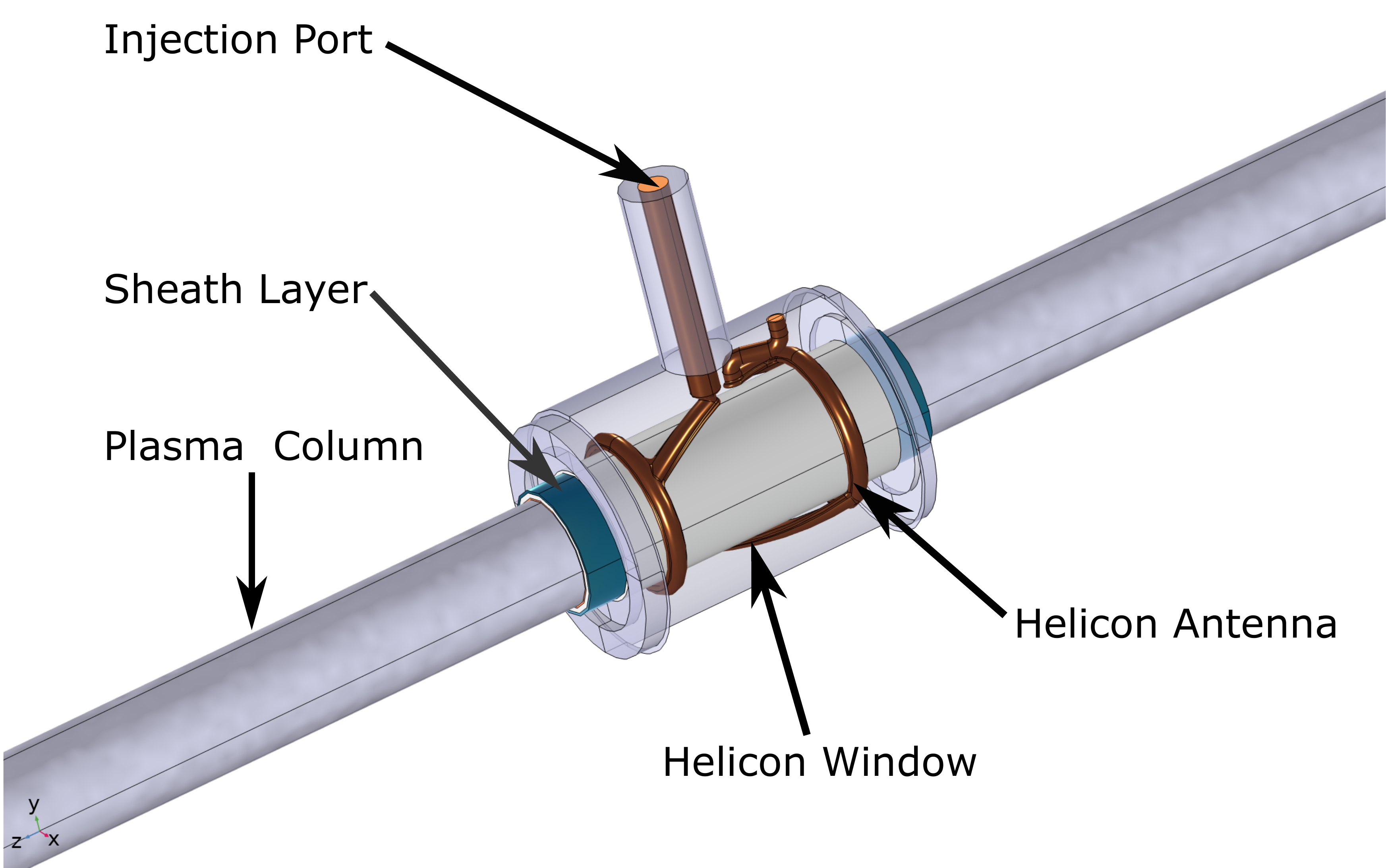}
  \caption{
  Three-dimensional COMSOL model of the Proto-MPEX helicon source,
  including the antenna, dielectric window, plasma, vacuum vessel,
  gas-injection assembly, and sheath-equivalent dielectric layer.
  }
  \label{fig:comsol_geometry}
  \end{figure}

  The electromagnetic calculation uses the three-dimensional Proto-MPEX
  COMSOL model developed in Ref.~\cite{Tierens:2026}. It resolves the
  helicon antenna, aluminum-nitride window, vacuum vessel, and plasma
  (Fig.~\ref{fig:comsol_geometry}). The realistic antenna naturally
  excites multiple azimuthal harmonics and produces three-dimensional
  absorption profile.

  The RF electric field satisfies
  \begin{equation}
  \nabla\times\nabla\times\mathbf E
  -k_0^2\boldsymbol{\epsilon}\mathbf E
  =
  -i\omega\mu_0\mathbf J_{\rm ant},
  \label{eq:maxwell}
  \end{equation}
  Here \(k_0=\omega/c\) is the vacuum wavenumber, \(c\) is the speed of
  light, \(\omega\) is the
  antenna angular frequency, \(\mu_0\) is the vacuum permeability, and
  \(\mathbf J_{\rm ant}\) is the imposed antenna-current density; \(i\) is
  the imaginary unit. After
  each outer iteration, the dielectric tensor is reconstructed from the
  updated HERMES density, temperature, and collisionality.

  RF-sheath effects at the dielectric window are represented by the
  sheath-equivalent dielectric layer (SEDL) formulation
  \cite{Beers:2021}. Three internal COMSOL iterations are performed for
  each plasma state before the absorbed power is transferred to HERMES.

  The collisional RF absorption is
  \begin{equation}
  Q_{\rm RF}
  =
  \frac{\omega\varepsilon_0}{2}
  \mathbf E^\dagger
  \boldsymbol{\epsilon}_{AH}
  \mathbf E,
  \label{eq:qrf}
  \end{equation}
  where \(\varepsilon_0\) is the vacuum permittivity, the dagger denotes
  conjugate transpose, and \(\boldsymbol{\epsilon}_{AH}\) is the dissipative
  anti-Hermitian component of the dielectric tensor
  \cite{Tierens:2026}. Because the dielectric and collisionality evolve,
  \(Q_{\rm RF}\) is recalculated after every outer iteration.

  \subsection{HERMES Plasma Transport Model}
  \label{sec:hermes}

  HERMES-3 \cite{hermes:2023} is a three-dimensional multi-fluid
  transport code built within BOUT++. We use its wide-grid,
  field-aligned formulation for linear devices, with a domain extending
  from the helicon source through the magnetic expansion to the target.

\begin{figure}
  \centering
  \includegraphics[width=\columnwidth]
  {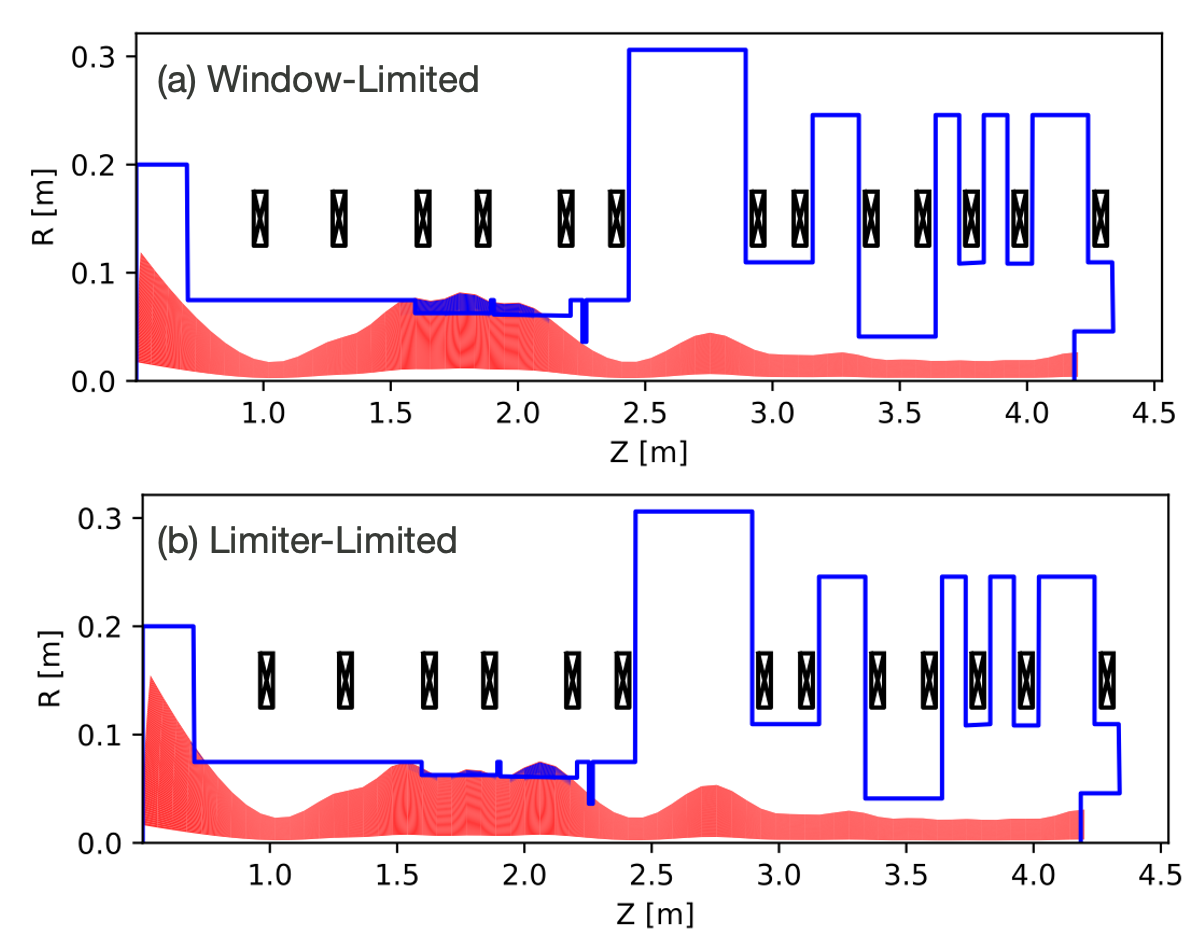}
  \caption{
  Wide-grid HERMES domains for the (a) WL and
  (b) LL configurations. Red denotes the field-aligned
  plasma mesh and blue the penalty layer used to impose Bohm-like losses.
  Both domains use \(64\times64\times64\) cells.
  }
  \label{fig:hermes_grid}
  \end{figure}

  Figure~\ref{fig:hermes_grid} shows the two computational domains. Each
  uses \(64\times64\times64\) radial, parallel, and azimuthal cells.
  Mask-based penalty regions impose Bohm-like losses at material
  boundaries without resolving the Debye sheath, following established
  applications in tokamak and linear-device geometries
  \cite{Angot2014Penalty}.

  HERMES assumes quasi-neutrality, \(n_e=n_i=n\), and evolves a
  drift-reduced Braginskii system,
  \begin{subequations}
  \begin{align}
  \frac{\partial n}{\partial t}
  &=
  -\nabla\cdot\boldsymbol{\Gamma}+S_n,
  \\
  \frac{\partial P_{\parallel s}}{\partial t}
  &=
  {\cal M}_s+S_{P,s},
  \\
  \frac{\partial U_s}{\partial t}
  &=
  {\cal E}_s+S_{E,s},
  \\
  \frac{\partial\varpi}{\partial t}
  &=
  {\cal V},
  \end{align}
  \end{subequations}
  where \(s\in\{e,i\}\) labels electrons and ions,
  \(P_{\parallel s}=m_sn v_{\parallel s}\), and \(U_s=3p_s/2\).
  Here \(n\) is the quasineutral plasma density, \(m_s\), \(p_s\), and
  \(v_{\parallel s}\) are the species mass, pressure, and parallel velocity,
  \(\boldsymbol{\Gamma}\) is the particle flux, \(S_n\), \(S_{P,s}\), and
  \(S_{E,s}\) are particle, momentum, and energy sources, and \(\varpi\) is
  the plasma vorticity.
  The operators \({\cal M}_s\), \({\cal E}_s\), and \({\cal V}\)
  represent momentum, energy, and vorticity evolution. 
  \ref{app:hermes} summarizes the complete equations and transport
  coefficients.

  {The AMJUEL (Atomic and Molecular Data for Fusion) database \cite{reiter2000data} supplies rates for ionization and recombination} against a prescribed
  deuterium background with density \(n_n=10^{19}~\mathrm{m^{-3}}\) and temperature
  \(T_n=0.1\)~eV. The uniform neutral background is a simplifying approximation
  for the long-neutral-mean-free-path regime. The tabulated rates assume
  Maxwellian electrons; an RF-generated hot tail could therefore modify
  the effective rates. Recycling is neglected. Charge exchange is also
  omitted because coupling it to a fixed cold-neutral background would
  overestimate the plasma-energy sink; Section~\ref{sec:power_balance} gives a
  post-processed upper bound.

  The COMSOL absorption enters the electron-energy equation directly:
  \begin{equation}
  S^{\rm RF}_{E,e}=Q_{\rm RF}.
  \label{eq:hermes_qrf}
  \end{equation}

  \begin{table}
  \caption{\label{tab:hermes_params}
  HERMES configuration used in the coupled calculations.
  }
  \begin{indented}
  \item[]\begin{tabular}{@{}>{\raggedright\arraybackslash}p{3.2cm}l@{}}
  \br
  Parameter & Model / value \\
  \mr
  Code                  & HERMES / BOUT++ \\
  Geometry              & Wide-grid, field aligned \\
  Working gas           & Deuterium (D$^+$) \\
  Grid                  & \(64\times64\times64\) \\
  Magnetic geometry     & Experimentally reconstructed \\
  Configurations        & WL and LL \\
  Atomic processes      & AMJUEL ionization/recombination \\
  Neutral density       & \(1\times10^{19}~\mathrm{m^{-3}}\) \\
  Neutral temperature   & 0.1 eV \\
  RF energy source      & COMSOL \(Q_{\rm RF}\) \\
  Cross-field dynamics  & Electrostatic/vorticity model \\
  Vorticity closure     & Boussinesq approximation \\
  Material boundary     & Mask-based penalty region \\
  Sheath treatment      & Bohm-like penalty sinks \\
  Surface recycling     & Neglected \\
  Reported state        & Statistically stationary average \\
  \br
  \end{tabular}
  \end{indented}
  \end{table}

  Table~\ref{tab:hermes_params} summarizes the HERMES model. The wall-loading
estimates include collisional RF heating (normalized to 16~kW), a HERMES
thermal-sheath proxy, a COMSOL-based RF-sheath proxy, and the surface-recombination
energy in the aggregate boundary power. They omit recycling and kinetic-neutral
transport, charge exchange (Section~\ref{sec:power_balance} gives a post-processed
upper bound), photon transport of volumetric radiation to the window, direct
dielectric RF dissipation, and lateral heat conduction in the AlN (through-thickness
conduction is included in the IR inversion). The COMSOL--HERMES coupling therefore
closes the feedback between RF absorption and the plasma dielectric but does not
give a complete power balance from injected antenna power to individual surfaces.

  \subsection{Self-Consistent COMSOL--HERMES Coupling}
  \label{sec:coupling}

  At each outer iteration the COMSOL absorption \(Q_{\rm RF}\) is mapped to
  the HERMES mesh and normalized so that
  \begin{equation}
  \int_V Q_{\rm RF}\,dV = 16~{\rm kW}.
  \label{eq:qrf_norm}
  \end{equation}
  Here \(V\) is the modeled plasma volume. The 16~kW is the effective
  collisionally absorbed power available for electron heating, prescribed from
  previous Proto-MPEX power accounting and COMSOL--SOLPS modeling
  \cite{Showers_2018,Islam:2023} and not adjusted to fit the measurements. The
  remainder of the injected power may be reflected, lost in the antenna system,
  or deposited through RF-sheath and direct wall channels, none of which enters
  the HERMES volumetric source.

\begin{figure}
  \centering
  \includegraphics[width=\linewidth]
  {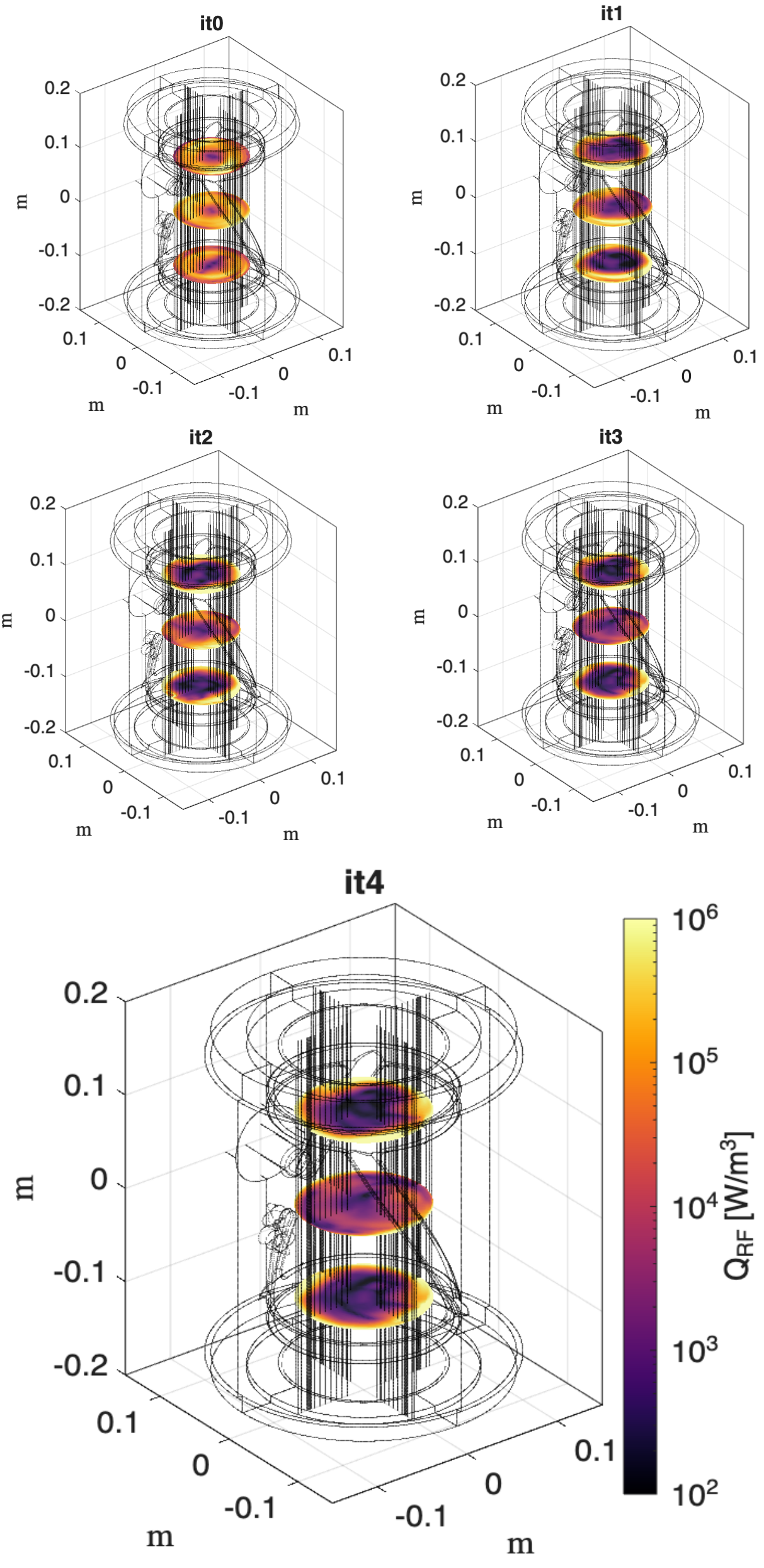}
  \caption{
  Evolution of \(Q_{\rm RF}\) over the outer iterations for the WL
  configuration. The wireframe denotes the helicon antenna.
  }
  \label{fig:rf_heating_window}
  \end{figure}

\begin{figure}
  \centering
  \includegraphics[width=\linewidth]
  {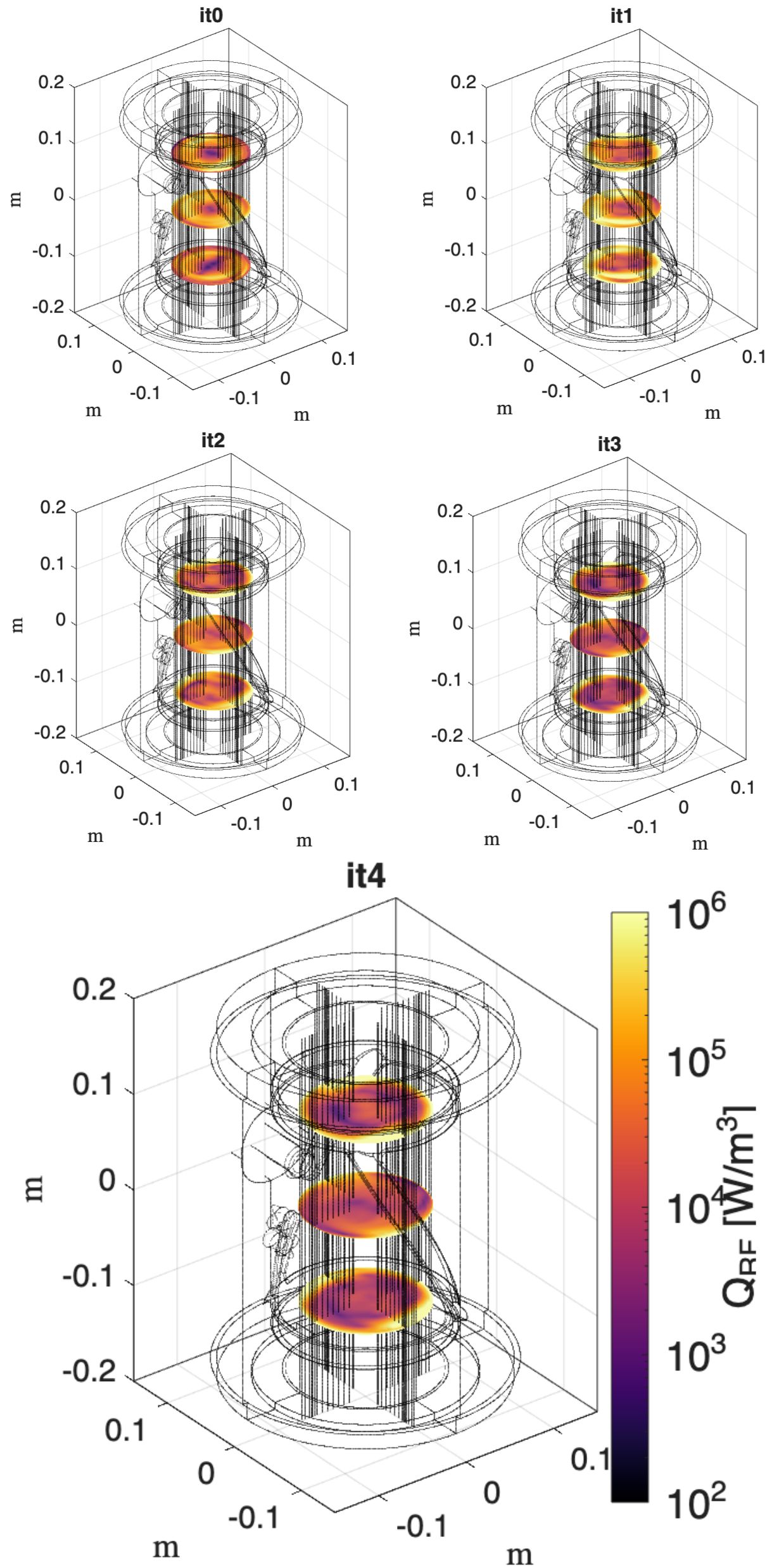}
  \caption{
  Evolution of \(Q_{\rm RF}\) over the outer iterations for the LL
  configuration. The final absorption is edge-localized and azimuthally
  asymmetric but differs from WL. The wireframe denotes the helicon antenna.
  }
  \label{fig:rf_heating_limiter}
  \end{figure}

  HERMES evolves the plasma to a statistically stationary state, after which
  the time-averaged \(n_e\) and \(T_e\) are mapped to COMSOL to update the
  dielectric tensor. This Picard fixed-point iteration, applied without
  relaxation, continues until both the plasma and \(Q_{\rm RF}\) converge.
  Figures~\ref{fig:rf_heating_window} and \ref{fig:rf_heating_limiter} show the
  evolution of \(Q_{\rm RF}\). The largest redistribution occurs between the
  uncoupled state (\(\mathrm{it0}\)) and the first coupled state
  (\(\mathrm{it1}\)); the distribution is effectively converged by
  \(\mathrm{it3}\)--\(\mathrm{it4}\). Because every iteration is normalized to
  16~kW, differences between the configurations are spatial redistributions.
  Both solutions develop edge-localized, non-axisymmetric absorption, with
  higher local power density and a more extended heated region near the
  dielectric in WL.

  \section{Reconstructed Plasma States}
  \label{sec:results}

  The wall heat load calculation inherits the density, temperature,
  collisionality, RF field, and magnetic connectivity of the reconstructed
  plasma. The WL case provides the DLP constraint, and both cases provide IR
  window maps.

  \subsection{WL Plasma Reconstruction}
  \label{sec:window}

  In the WL configuration, the LUFS intersects the helicon dielectric window,
  producing strong RF-driven plasma generation and window heating. This case
  is therefore the most stringent test of the coupled RF--plasma model.
  \subsubsection{Evolution of Plasma Profiles:}
  \label{sec:window_profiles}

\begin{figure}
  \centering
  \includegraphics[width=\linewidth]
  {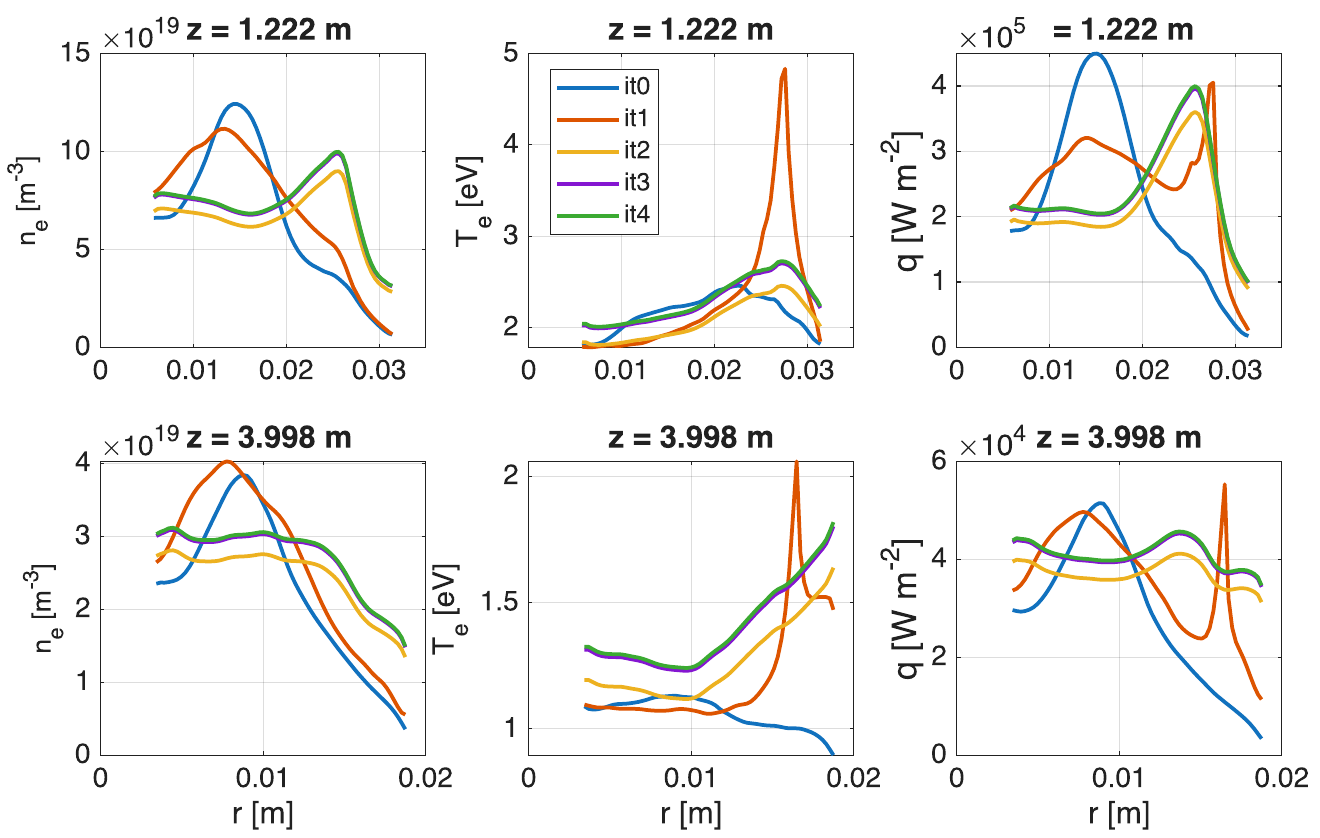}
  \caption{
  Evolution of azimuthally averaged radial profiles during successive
  COMSOL--HERMES iterations for the WL configuration.
  Electron density (left), electron temperature (center), and parallel
  heat flux (right) are shown at representative axial locations.
  }
  \label{fig:window_radial_profiles}
  \end{figure}

\begin{figure}
  \centering
  \includegraphics[width=\linewidth]
  {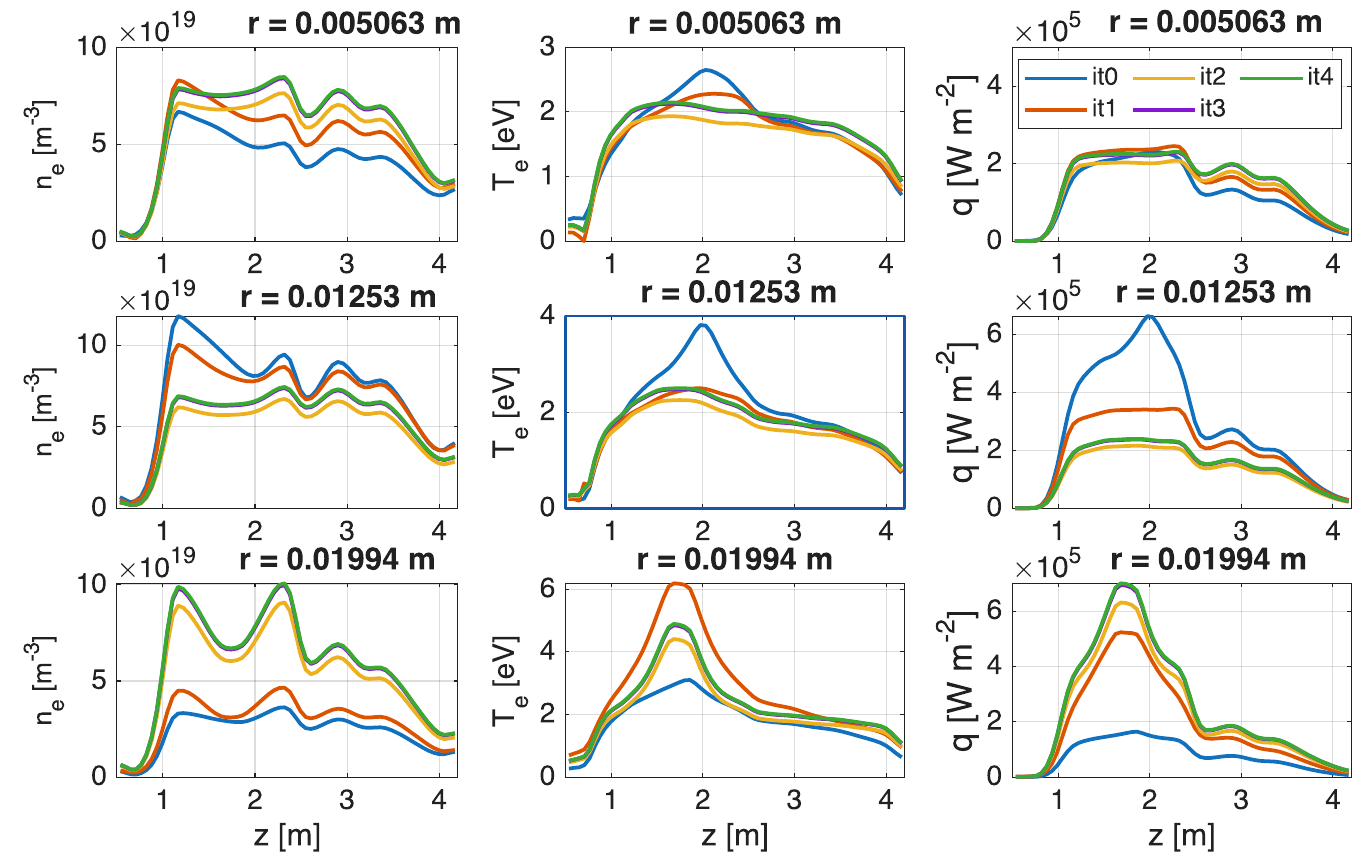}
  \caption{
  Evolution of azimuthally averaged axial profiles during successive
  COMSOL--HERMES iterations for the WL configuration.
  Electron density (left), electron temperature (center), and parallel
  heat flux (right) are shown at representative radial locations.
  }
  \label{fig:window_axial_profiles}
  \end{figure}

  Figures~\ref{fig:window_radial_profiles} and
  \ref{fig:window_axial_profiles} show the evolution of the azimuthally
  averaged profiles. The largest change occurs in the first outer iteration,
  when the updated dielectric redistributes the RF absorption; later iterations
  give only modest corrections.

  At $z=1.22$~m, near the upstream helicon region, the center-peaked electron
  density broadens and develops enhanced edge density. Farther downstream the
  density changes weakly because parallel transport from the source dominates
  local production. The electron temperature stays concentrated in a narrow
  edge layer near the antenna, established during the first coupled update;
  parallel conduction broadens it downstream without removing its edge
  localization. The parallel heat flux, $q\approx q=n_e(eT_e)c_s$, forms its
  dominant channel during the first coupled iteration and remains aligned with
  the RF-heating region. The axial profiles confirm that the evolution occurs
  within the source ($1\lesssim z\lesssim2$~m); beyond the expansion region the
  profiles vary smoothly toward the target. The source therefore sets the
  plasma equilibrium, and field-aligned transport the downstream state.

  \subsubsection{Convergence of the Self-Consistent Solution:}
  \label{sec:window_convergence}

  Convergence is quantified by the normalized relative $L_2$ difference
  between successive iterations (\ref{app:NGC}; Figs.~\ref{fig:window_radial_l2}
  and \ref{fig:window_axial_l2}). The largest change occurs from the uncoupled
  state ($\mathrm{it0}$) to the first coupled iteration ($\mathrm{it1}$), after
  which the differences decrease monotonically, fastest for the density and
  more slowly for the temperature and parallel heat flux, which respond
  directly to RF heating. Across the sampled profiles the initial differences
  are about 10--65\%, fall below 5\% at the next update, and fall below about
  1\% by the $\mathrm{it2}\rightarrow\mathrm{it3}$ update. The largest
  residuals remain in the source; downstream profiles converge faster because
  they are set by transport from the source.

  The profiles are effectively converged by $\mathrm{it3}$--$\mathrm{it4}$, so
  the iteration is stable despite the nonlinear feedback between RF absorption
  and plasma transport.
  \subsubsection{Three-Dimensional Plasma Structure:}
  \label{sec:window_2d}

\begin{figure}
  \centering
  \includegraphics[width=\linewidth]
  {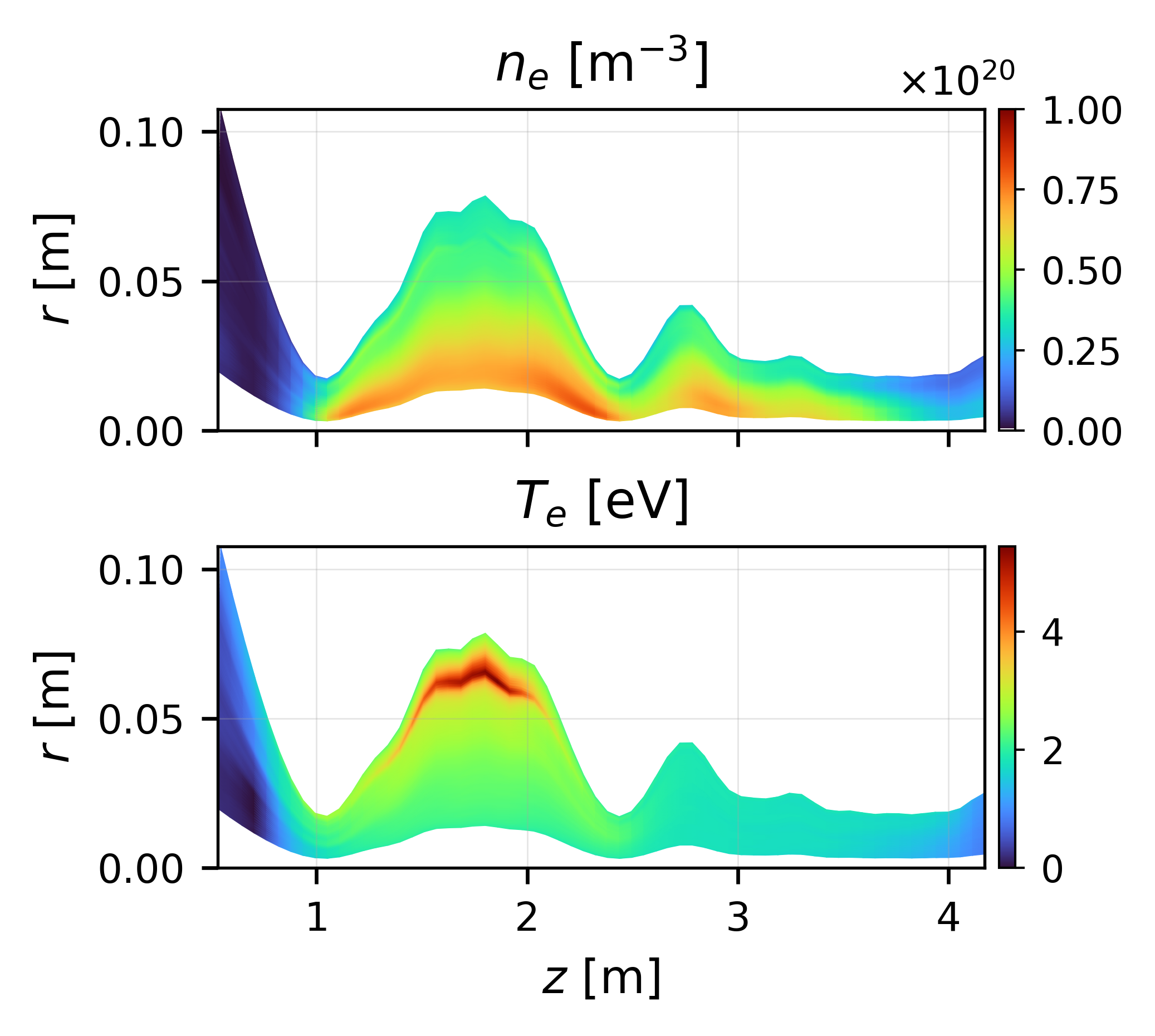}
  \caption{
  Converged WL solution in the $r$--$z$ plane:
  (a) electron density and (b) electron temperature.
  }
  \label{fig:window_rz}
  \end{figure}

\begin{figure*}
  \centering
  \includegraphics[width=0.8\linewidth]{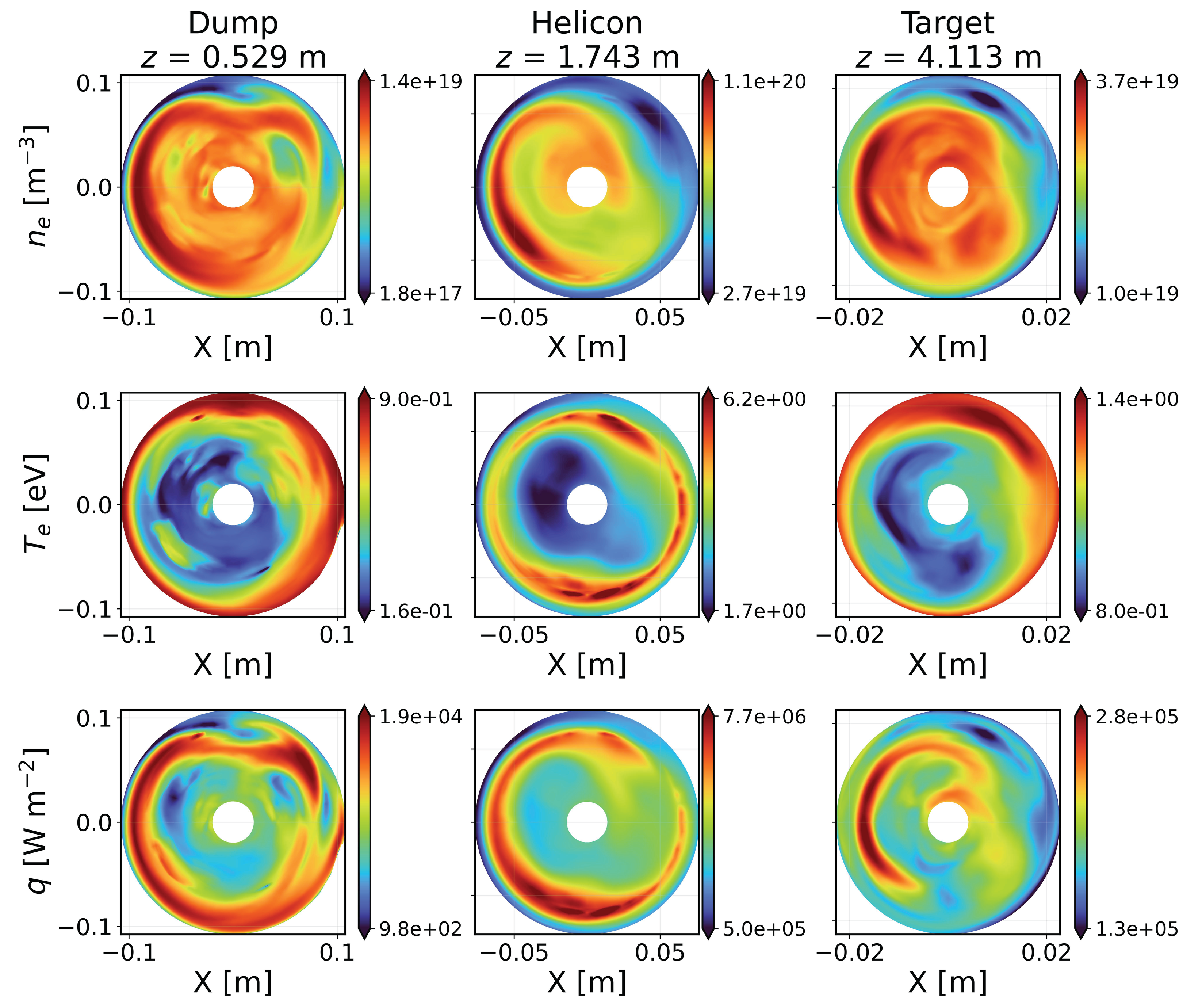}
  \caption{
  Radial--azimuthal structure of the converged WL plasma at
  the dump plate ($z=0.529$~m), helicon source ($z=1.743$~m), and target
  ($z=4.113$~m). Electron density (top), electron temperature (middle),
  and parallel heat flux (bottom) are shown. Each column uses its own
  radial domain and color scale. The central blank region is a coordinate
  singularity of the radial--parallel--azimuthal mesh, not a physical
  plasma cavity.
  }
  \label{fig:window_theta_structure}
  \end{figure*}

  Figures~\ref{fig:window_rz} and \ref{fig:window_theta_structure} show the
  converged plasma. In the $r$--$z$ plane (Fig.~\ref{fig:window_rz}) the electron density has peak about
  $1\times10^{20}$~m$^{-3}$ in the helicon source and forms an extended column
  through the magnetic expansion, decreasing gradually downstream while
  remaining radially broad, consistent with efficient parallel particle
  transport. The electron temperature is more strongly localized, with its
  maximum in the RF-heated edge layer near the antenna (consistent with other Proto-MPEX measurements\cite{kafle:2018}): particles spread across
  the column, whereas the deposited RF energy stays near the edge.

  The radial--azimuthal cross-sections (Fig.~\ref{fig:window_theta_structure}) show intrinsically three-dimensional
  structure. Within the source, the density and temperature are localized near
  the strongest RF absorption, and the parallel heat flux forms edge-localized
  lobes that remain identifiable through the magnetic expansion. Their
  amplitudes decrease downstream but their azimuthal positions are largely
  preserved, showing that transport is controlled by the magnetic connectivity
  established in the source.

  These magnetically connected flux tubes carry the energy of the localized RF
  absorption downstream and provide the transport pathway for localized window
  heating.
\subsubsection{Comparison with DLP Measurements:}
\label{sec:window_dlp_validation}

\begin{figure}
\centering
\includegraphics[width=\columnwidth]
{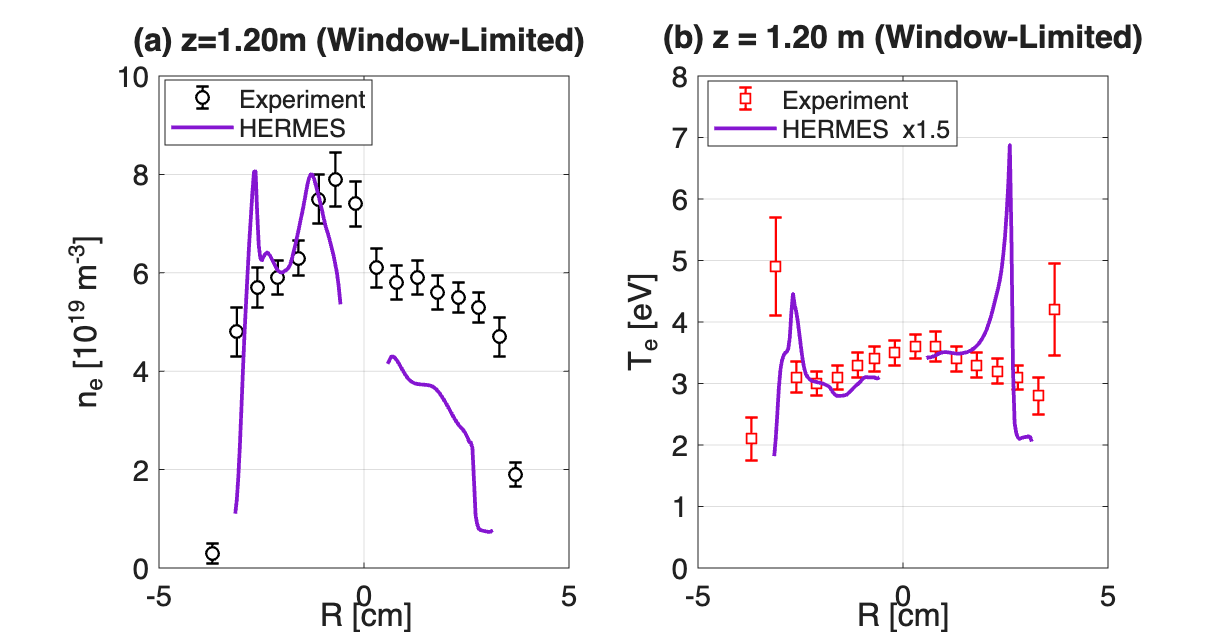}
\caption{
Comparison of the converged COMSOL--HERMES solution
with DLP measurements for the WL configuration at
$z=1.20$~m: (a) electron density and (b) electron
temperature. Error bars denote experimental
uncertainty. The calculated temperature is multiplied by 1.5 only to
compare the radial profile shape.
}
\label{fig:window_validation}
\end{figure}

Figure~\ref{fig:window_validation} compares the converged WL profiles
with DLP measurements at $z=1.20$~m.

The calculated electron density has the measured order of magnitude and
overlaps the measured profile over part of the negative-radius side, but does
not reproduce the measured radial asymmetry, particularly at positive radius.
The region near $r=0$ and the full experimental SOL width are not resolved by
the field-aligned HERMES mesh and should not be read as physical depletion, and
the comparison carries an estimated $\pm5$~mm uncertainty in the DLP $r=0$
reference.

The unscaled HERMES electron temperature is about a factor of 1.5 below the
measured central value. Figure~\ref{fig:window_validation}(b) therefore also
shows it multiplied by 1.5 solely to compare the profile shape, with no
adjustment to the simulation or its 16~kW source. After scaling, the calculated
and measured profiles have comparable large-scale radial variation, although
local differences remain. The DLP comparison thus provides an independent
constraint: the model captures the measured order of magnitude and principal
radial variation of $n_e$ and $T_e$, while differences in radial asymmetry and
absolute temperature are addressed in Section~\ref{sec:discussion}.
  \subsection{LL Plasma Reconstruction}
  \label{sec:limiter}

  In the LL configuration, the cylindrical limiter intercepts the LUFS before
  the dielectric window, changing the edge connection lengths and the magnetic
  connection between the RF-heated plasma and the window.
  \subsubsection{Evolution of Plasma Profiles:}
  \label{sec:limiter_profiles}

\begin{figure}
  \centering
  \includegraphics[width=\linewidth]
  {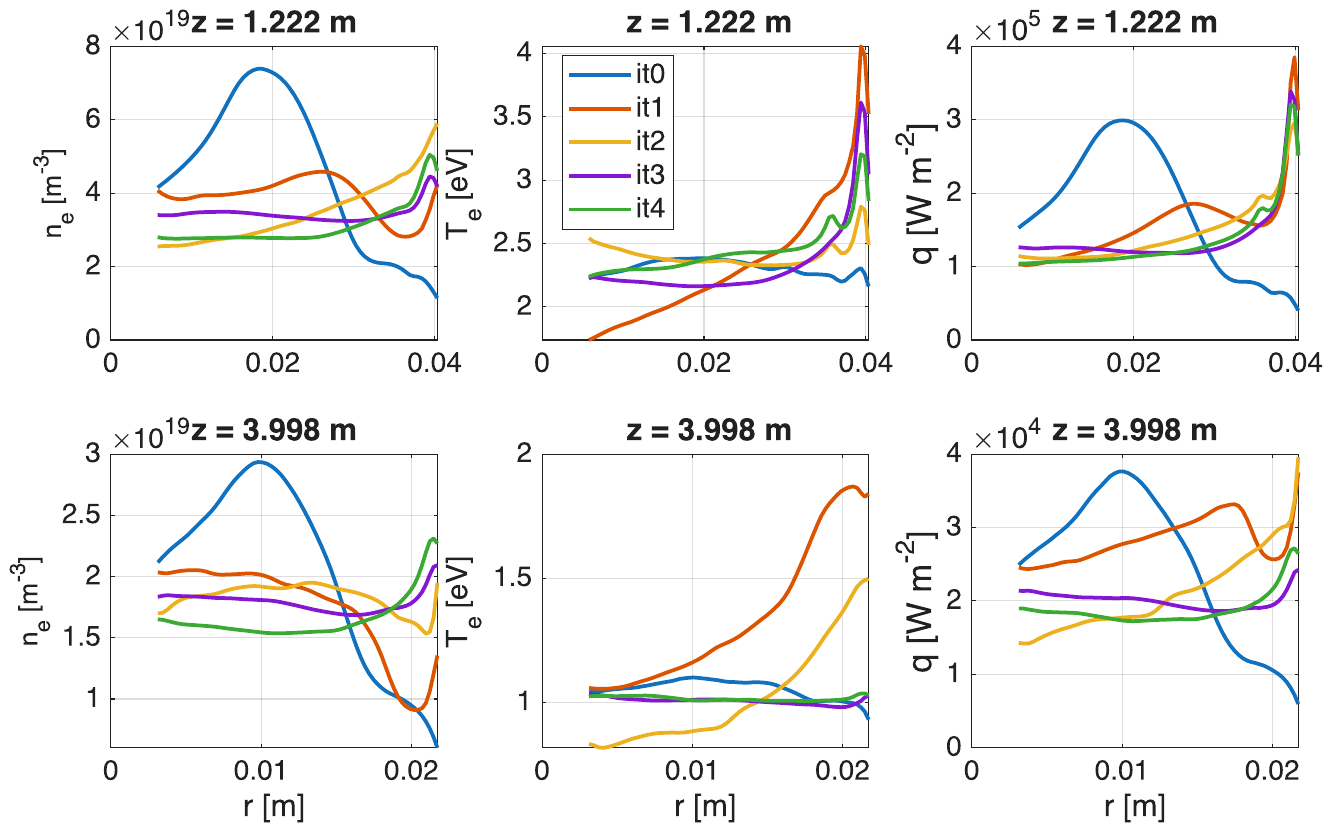}
  \caption{
  Evolution of azimuthally averaged radial profiles during successive
  COMSOL--HERMES iterations for the LL configuration.
  Electron density (left), electron temperature (center), and parallel
  heat flux (right) are shown at representative axial locations.
  }
  \label{fig:limiter_radial_profiles}
  \end{figure}

\begin{figure}
  \centering
  \includegraphics[width=\linewidth]
  {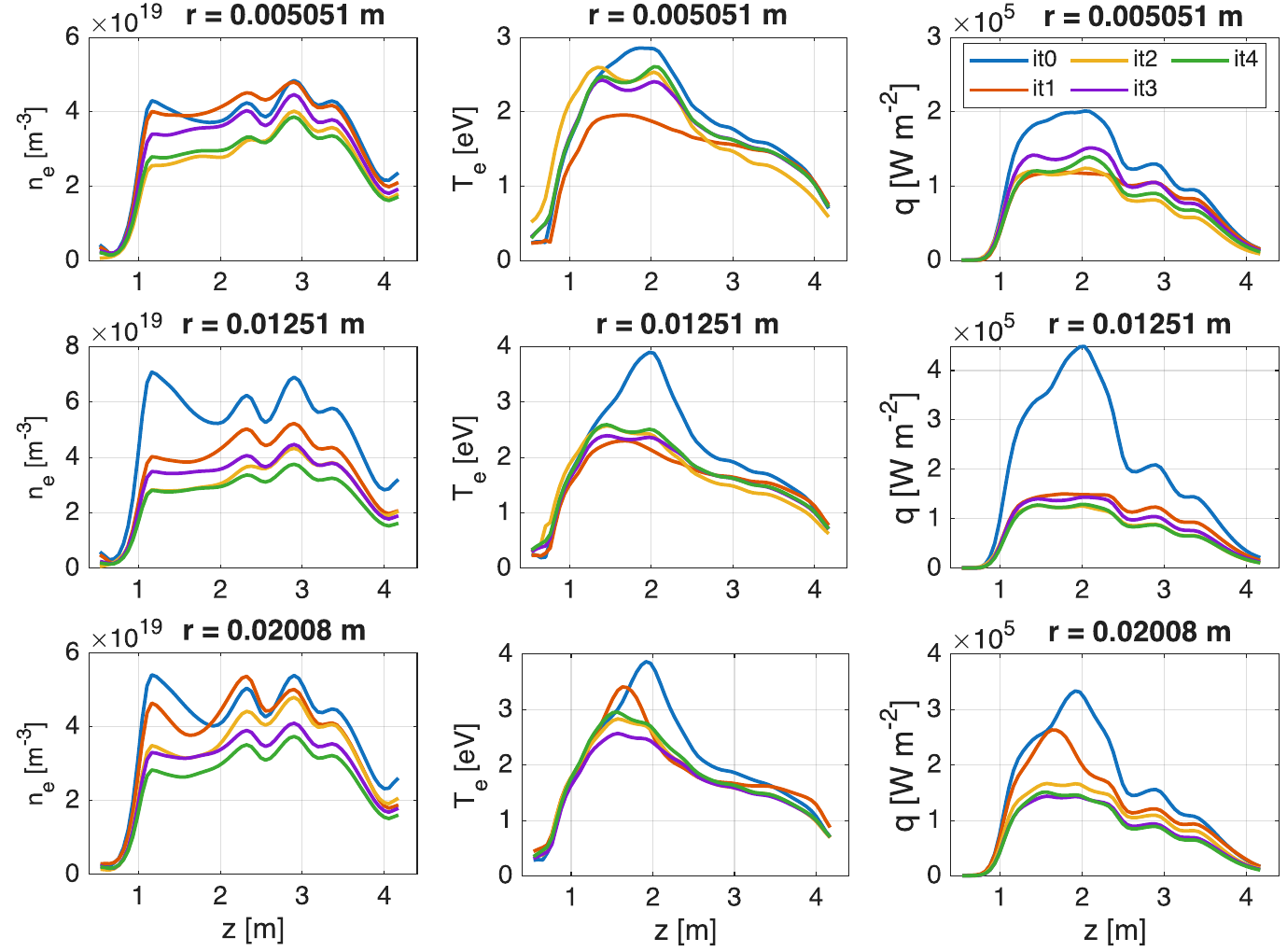}
  \caption{
  Evolution of azimuthally averaged axial profiles during successive
  COMSOL--HERMES iterations for the LL configuration.
  Electron density (left), electron temperature (center), and parallel
  heat flux (right) are shown at representative radial locations.
  }
  \label{fig:limiter_axial_profiles}
  \end{figure}

  Figures~\ref{fig:limiter_radial_profiles} and
  \ref{fig:limiter_axial_profiles} show the evolution of the averaged profiles.
  As in WL, the dominant adjustment occurs in the first coupled iteration. The
  principal difference is the lower density: the peak source density is below
  about $4\times10^{19}$~m$^{-3}$, about half the WL value, still concentrated
  near the edge, with the downstream state set by parallel transport. The
  electron temperature shows a sharper edge enhancement because the same RF
  power is deposited into fewer particles, so the heating location is largely
  unchanged. Despite the higher local edge temperature, the lower pressure
  reduces the parallel heat-flux proxy throughout the device, giving weaker
  transported power with the same field-aligned topology.

  \subsubsection{Convergence of the Self-Consistent Solution:}
  \label{sec:limiter_convergence}

  Figures~\ref{fig:limiter_radial_l2} and \ref{fig:limiter_axial_l2} show a
  history similar to WL: the largest change is between the uncoupled and first
  coupled iterations, the $L_2$ differences then decrease monotonically, and
  only minor changes remain by the third to fourth iteration. The similar
  behavior shows that the coupling is stable for substantially different
  equilibria.

  \subsubsection{Three-Dimensional Plasma Structure:}
  \label{sec:limiter_2d}

\begin{figure}
  \centering
  \includegraphics[width=\linewidth]
  {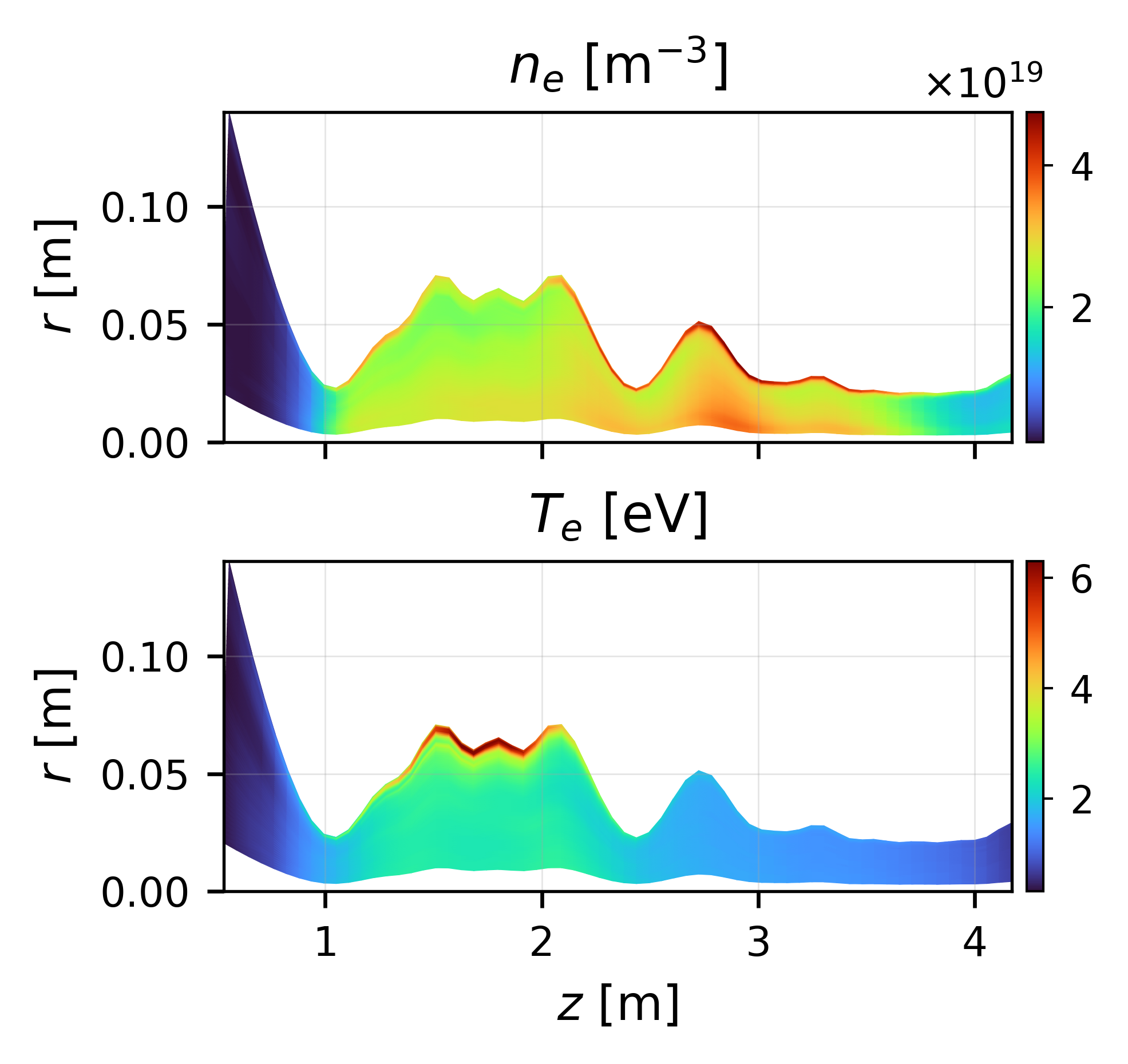}
  \caption{
  Converged LL solution in the $r$--$z$ plane at
  $\theta=0$: (a) electron density and (b) electron temperature.
  }
  \label{fig:limiter_rz}
  \end{figure}

\begin{figure*}
  \centering
  \includegraphics[width=0.8\linewidth]
{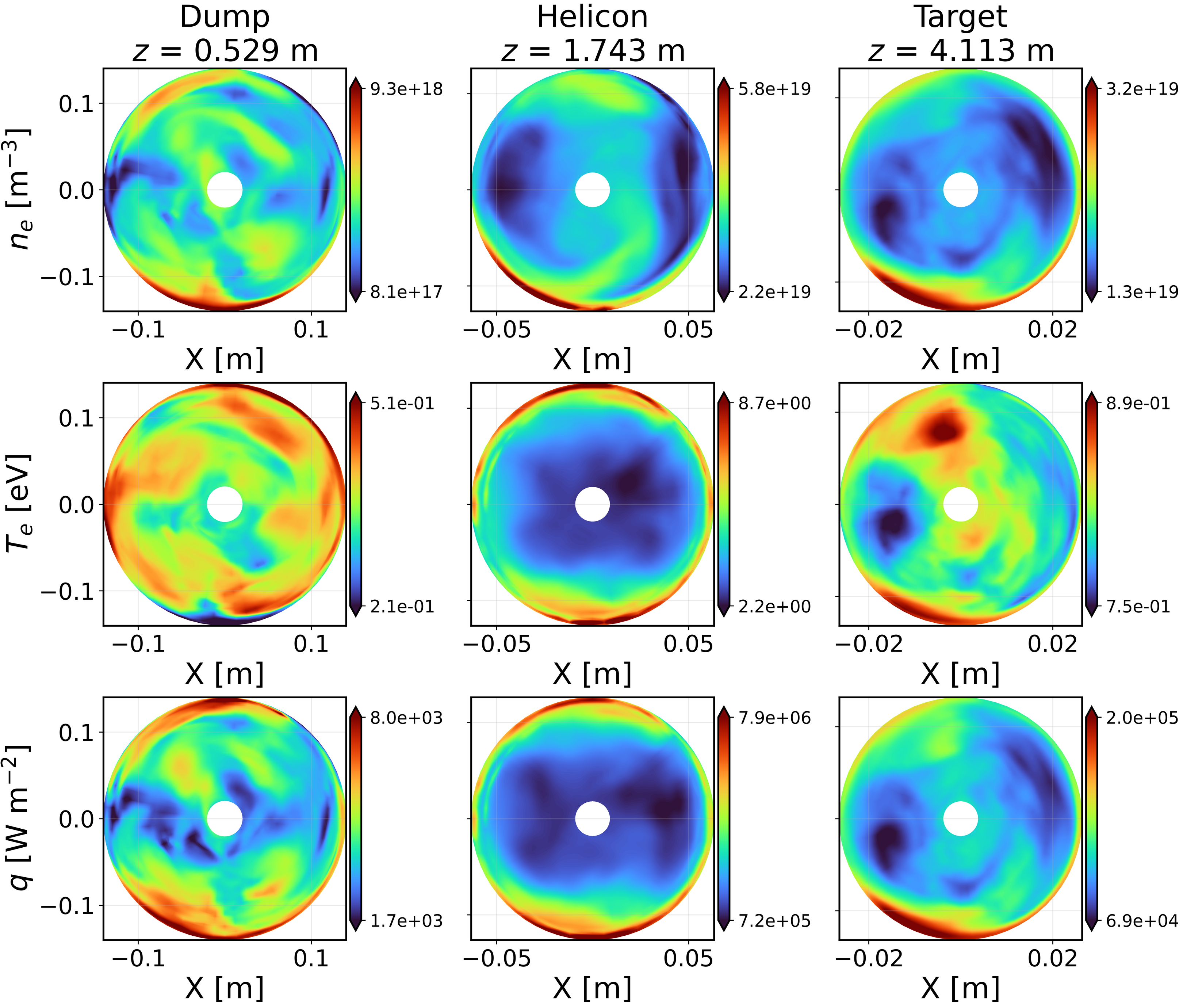}
  \caption{
  Radial--azimuthal structure of the converged LL plasma at
  the dump plate ($z=0.5295$~m), helicon source ($z=1.743$~m), and
  target ($z=4.113$~m). Electron density (top), electron temperature
  (middle), and parallel heat flux (bottom) are shown. Each column uses
  its own radial domain and color scale and should not be compared
  quantitatively by color. The central blank region is a coordinate
  singularity of the radial--parallel--azimuthal mesh, not a physical
  plasma cavity.
  }
  \label{fig:limiter_theta}
  \end{figure*}

  Figures~\ref{fig:limiter_rz} and \ref{fig:limiter_theta} show the converged
  LL plasma. Relative to WL it has lower density, stronger edge-temperature
  localization, and weaker parallel heat transport, with the density,
  temperature, and parallel heat flux organized along the same magnetic
  pathways; magnetic expansion broadens the downstream footprint while the
  lower pressure reduces its magnitude. The LL calculation therefore changes
  the strength of transport more than its three-dimensional distribution. This
  is a response to the complete LL equilibrium and cannot be separated into
  limiter, field-strength, and mirror-ratio effects.

  No shot-matched LL DLP profile exists, so the enhanced LL edge density is a
  model prediction. Moreover, the uniform $0.1$~eV neutral background may
  contribute to the discrepancy. Synchronized Proto-Lite measurements\cite{KumarProtoLite2026} will
  allow quantitative LL validation in future (Section~\ref{sec:discussion}).

\section{Helicon-Window Heat Loading}
\label{sec:window_heat}

The reconstructed RF--plasma state is used to estimate
heat deposition on the helicon window and to determine
how magnetic accessibility, plasma supply, and sheath
acceleration shape the observed loading. The window
model combines a thermal-sheath contribution derived
from the HERMES plasma state with an RF-sheath
contribution obtained from the COMSOL field solution.
The two contributions are summed before comparison with
IR measurements.

A key feature of the HERMES solution is the dense edge plasma. The window heat
load is therefore not set by the RF-sheath voltage alone but by the overlap of
incident plasma heat flux with the energy ions gain across the sheath: regions of
large $V_{\rm RF}$ can produce little heating where the plasma supply is weak,
whereas regions of strong plasma access can remain predominantly thermal even
for moderate $V_{\rm RF}$.

The comparison with experiment is morphological, not calorimetric: the
prescribed 16~kW is not the injected RF power, and the reduced wall model does
not close an injected-power-to-wall-power balance. In WL, the reference magnetic flux
surface reaches the window near the local coordinate $z=0$ ($z=1.745$~m in
device coordinates); in LL, the LUFS intersects the limiter, intercepting part of
the parallel plasma flux that would reach the window. Local heating is governed
by plasma density and temperature, magnetic incidence, and RF-sheath
acceleration.

\subsection{Reduced Thermal- and RF-Sheath Window Model}
\label{sec:rf_sheath_heat_flux}

Each outer COMSOL--HERMES step contains the internal SEDL iterations of
Section~\ref{sec:comsol}, which converge the rectified DC sheath voltage and the
sheath-corrected RF field. The radial electric field at the cylindrical window
is

\begin{equation}
E_r=
\frac{xE_x+yE_y}{\sqrt{x^2+y^2}},
\label{eq:er_window}
\end{equation}

where $x$ and $y$ are Cartesian coordinates transverse
to the device axis. The effective RF voltage across the
SEDL is approximated as

\begin{equation}
V_{\rm RF}=d_s|E_r|,
\qquad
d_s=2~{\rm mm}.
\label{eq:vrf_sheath}
\end{equation}

The incident ion-flux proxy at the cylindrical window is

\begin{equation}
\Gamma_{i,w}
=
n_e C_s
\left|\frac{B_r}{B_z}\right|,
\qquad
C_s=
\left(\frac{3T_e}{m_D}\right)^{1/2},
\label{eq:ion_flux_rf_sheath}
\end{equation}

where $m_D$ is the deuteron mass. This post-processing sound speed differs from the
HERMES boundary closure (\ref{app:hermes}) by a constant factor, which cancels in
the peak-normalized maps and in the ratio $q_{\rm RF}/q_{\rm th}$ below. For the cylindrical
window, the surface normal is radial. With negligible
$B_\phi$ and a predominantly axial magnetic field,

\[
|\mathbf b\cdot\mathbf n|
=
\frac{|B_r|}{\sqrt{B_r^2+B_z^2}}
\simeq
\left|\frac{B_r}{B_z}\right|,
\]

so $\lvert B_r/B_z\rvert$ is used as the field-line
incidence weighting.

The thermal- and RF-sheath contributions are

\begin{align}
q_{\rm th}
&=
\gamma_{\rm sh}\Gamma_{i,w}T_e,
&
\gamma_{\rm sh}&=7,
\label{eq:qthermal_sheath}\\
q_{\rm RF}
&=
e\Gamma_{i,w}V_{\rm RF},
\label{eq:qrf_sheath}
\end{align}

where $T_e$ is expressed as an energy in
Eq.~\ref{eq:qthermal_sheath}. {We adopt $\gamma_{\rm sh}=7$ as the total electron-plus-ion sheath heat-transmission coefficient\cite{Stangeby2000} for the reduced estimate with $T_e=T_i$; \ref{app:hermes} describes the sheath-coefficient convention used in the boundary treatment.} The modeled window
heat-flux proxy is

\begin{equation}
q_{\rm model}=q_{\rm th}+q_{\rm RF}.
\label{eq:qmodel_window}
\end{equation}

Both terms scale with the incident ion flux, so a large RF-sheath voltage
cannot generate a large heat flux where the local plasma supply is weak. Their
relative contribution is

\begin{equation}
\frac{q_{\rm RF}}{q_{\rm th}}
=
\frac{eV_{\rm RF}}
{\gamma_{\rm sh}T_e}.
\label{eq:qrf_qth_ratio}
\end{equation}

In the present solutions more than 90\% of the surface-integrated reduced window
load comes from $q_{\rm th}$. The RF sheath nevertheless remains locally
important where appreciable $V_{\rm RF}$ overlaps sufficient incident plasma
flux.

The incidence weighting limits the model near $z=0$, where the field is
nearly tangent to the window and $B_r\rightarrow0$. The calculated heat flux is
suppressed there, producing the dark band in Fig.~\ref{fig:window_heat_map}.
This follows from the local incidence approximation and does not imply
vanishing physical heat flux; finite ion orbits, cross-field transport, sheath
electric fields, and fully three-dimensional particle--surface incidence are not
represented.

For comparison with IR thermography, each experimental and modeled map is
normalized by its maximum,

\begin{align}
\widetilde q_{\rm exp}
&=
\frac{q_{\rm exp}}{q_{{\rm peak},{\rm exp}}},
&
\widetilde q_{\rm model}
&=
\frac{q_{\rm th}+q_{\rm RF}}
{\max(q_{\rm th}+q_{\rm RF})}.
\label{eq:qrf_normalized}
\end{align}

so the comparison addresses spatial morphology and configuration dependence,
not absolute modeled wall power.

\subsection{Experimental IR Reconstruction and Model Comparison}
\label{sec:window_heat_validation}

The experimental maps are reconstructed helicon-window
heat fluxes obtained from IR thermography following
Ref.~\citenum{Caneses:2021}. IR emission from the inner
AlN surface is imaged through a ZnSe viewport and an
internal stainless-steel mirror at an approximately
$12^\circ$ viewing angle. The measured radiance is
converted to surface temperature using the calibrated
directional AlN emissivity and ZnSe transmission. A
pinhole-camera homography maps the images onto the
cylindrical window coordinates $(\theta,z)$, with $z$ measured from the antenna
center and positive toward the limiter. The IR window center lies 2~cm toward the
dump from the antenna center, and the maps are displaced accordingly.
Measurements from repeated discharges and multiple
views provide near-circumferential coverage, and the
time-dependent surface temperature is converted to
incident heat flux using an inverse one-dimensional
heat-diffusion calculation for the finite-thickness AlN
window \cite{Caneses:2021}.

\begin{figure*}
\centering
\includegraphics[width=0.94\linewidth]
{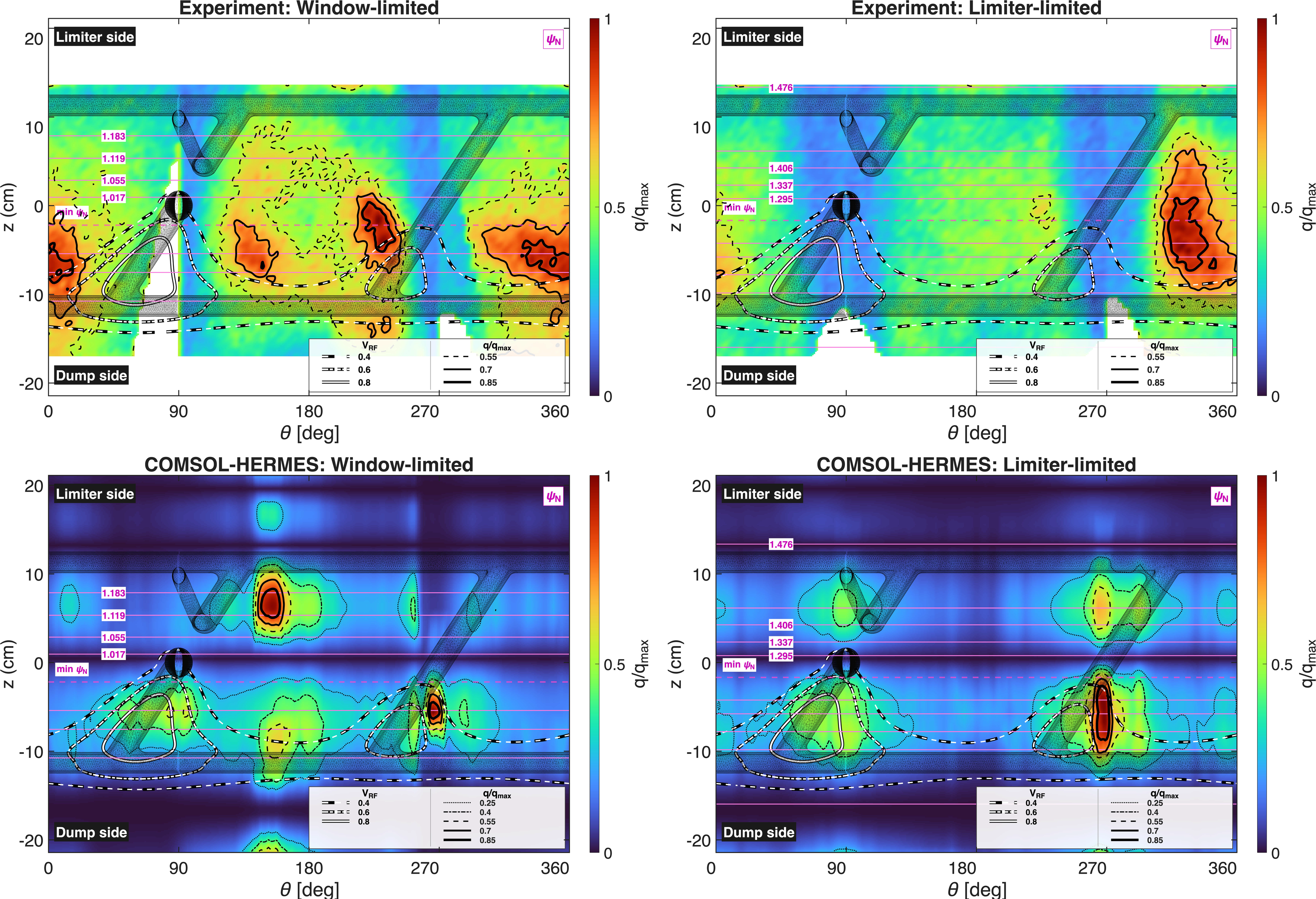}
\caption{
Comparison of the peak-normalized experimental helicon-window heat flux
(top) and combined COMSOL--HERMES thermal- and RF-sheath diagnostic (bottom)
for the window-limited (WL, left) and limiter-limited (LL, right)
configurations. Black contours show normalized heat flux, white curves
normalized $V_{\rm RF}$, and magenta curves the case-specific magnetic-flux
coordinate $\psi_N$. The vertical axis is the axial position $z$ relative to the
antenna center, positive toward the limiter; the antenna ground arm lies on the
limiter side, and the experimental maps and $\psi_N$ lines are displaced 2~cm
toward the dump to place the IR window center relative to the antenna. The
modeled minimum near $z=0$ results from the incidence factor $|B_r/B_z|$.
}
\label{fig:window_heat_map}
\end{figure*}

Figure~\ref{fig:window_heat_map} compares the
peak-normalized experimental heat-flux maps with the
combined COMSOL--HERMES thermal- and RF-sheath
diagnostic for WL and LL. Black contours show normalized
heat flux, white contours show normalized $V_{\rm RF}$,
and magenta contours show the case-specific magnetic-flux
coordinate $\psi_N$. In WL, the limiting flux surface
reaches the dielectric window, whereas in LL the LUFS
intersects the limiter. The $\psi_N$ contours therefore
indicate plasma accessibility within each configuration
and should not be compared numerically between WL and LL.

The measured peak heat fluxes are approximately $0.64\pm0.14~{\rm
MW\,m^{-2}}$ in WL and $0.66\pm0.102~{\rm MW\,m^{-2}}$ in LL, so the limiter
produces no measurable reduction of the local peak. The integrated experimental
window load, however, decreases from about 34.7~kW in WL to 23.2~kW in LL, a
reduction of about 33\%: the dominant response is a reduction and
redistribution of the heating footprint, not of its maximum.

In WL, the measured heating is broad and distributed
over several axial and azimuthal regions. The strongest
experimental hotspots are preferentially located within
the magnetically accessible region near the minima of
$\psi_N$, where the reconstructed plasma supply to the
window is comparatively large. The COMSOL--HERMES
calculation likewise produces several spatially separated
heating structures within the central window section
bounded by the antenna current straps. Although the
modeled structures are generally narrower and do not
reproduce every experimental hotspot, they capture the
association between enhanced heat loading and strong
plasma accessibility.

The spatial relationship between the heat flux and $V_{\rm RF}$ constrains the
heating mechanism. The largest $V_{\rm RF}$ structures follow the antenna-field
pattern near the current straps\cite{myra2021tutorial, Colas_2005}, whereas the strongest experimental heat-flux
features concentrate in the plasma-accessible minimum $\psi_N$ band. A large
rectified RF voltage is therefore not by itself a predictor of a hotspot;
RF-enhanced deposition requires the RF acceleration region to overlap
sufficient incident plasma flux, consistent with the reduced model's
predominantly thermal integrated heat load and localized RF-sheath contribution. Similar observation have also been made in other fusion experiments and modeling\cite{Diab_2026, kumar:2026:ITER}.

In LL, the LUFS is intercepted by the limiter before
reaching the window. Experimentally, the broad central
heating is suppressed and the remaining heat load becomes
more localized. The modeled map shows the same
qualitative reorganization: regions strongly populated
in WL become weak in LL, while the remaining heat flux
is concentrated into fewer structures. This behavior
is consistent with removal of part of the high-flux,
window-connected plasma region by the limiter.

The agreement remains qualitative rather than
pointwise. Several experimental hotspots are reproduced
only approximately, while others are displaced or
absent, and the modeled structures are generally
narrower. Geometric-registration uncertainty may
contribute to the displacement of individual features,
but it cannot explain differences in footprint width
and multiplicity. The reduced wall-incidence treatment,
particularly near grazing magnetic incidence, remains
an additional limitation.

The window heat-load pattern is thus governed by the spatial overlap of plasma
supply and sheath acceleration, not by RF-sheath voltage alone. The
concentration of heating near the $\psi_N$ minimum and the ${>}90\%$ thermal
contribution in the reduced model support a predominantly plasma-flux-driven,
thermal-sheath interpretation of the integrated load, with RF-sheath
acceleration adding a local ion-energy gain. The remaining differences between
modeled and measured patterns likely reflect physics absent from the reduced
treatment (Section~\ref{sec:discussion}).
\subsection{HERMES Boundary-Power Redistribution}
\label{sec:power_balance}

\begin{figure*}
\centering
\includegraphics[width=0.7\textwidth]
{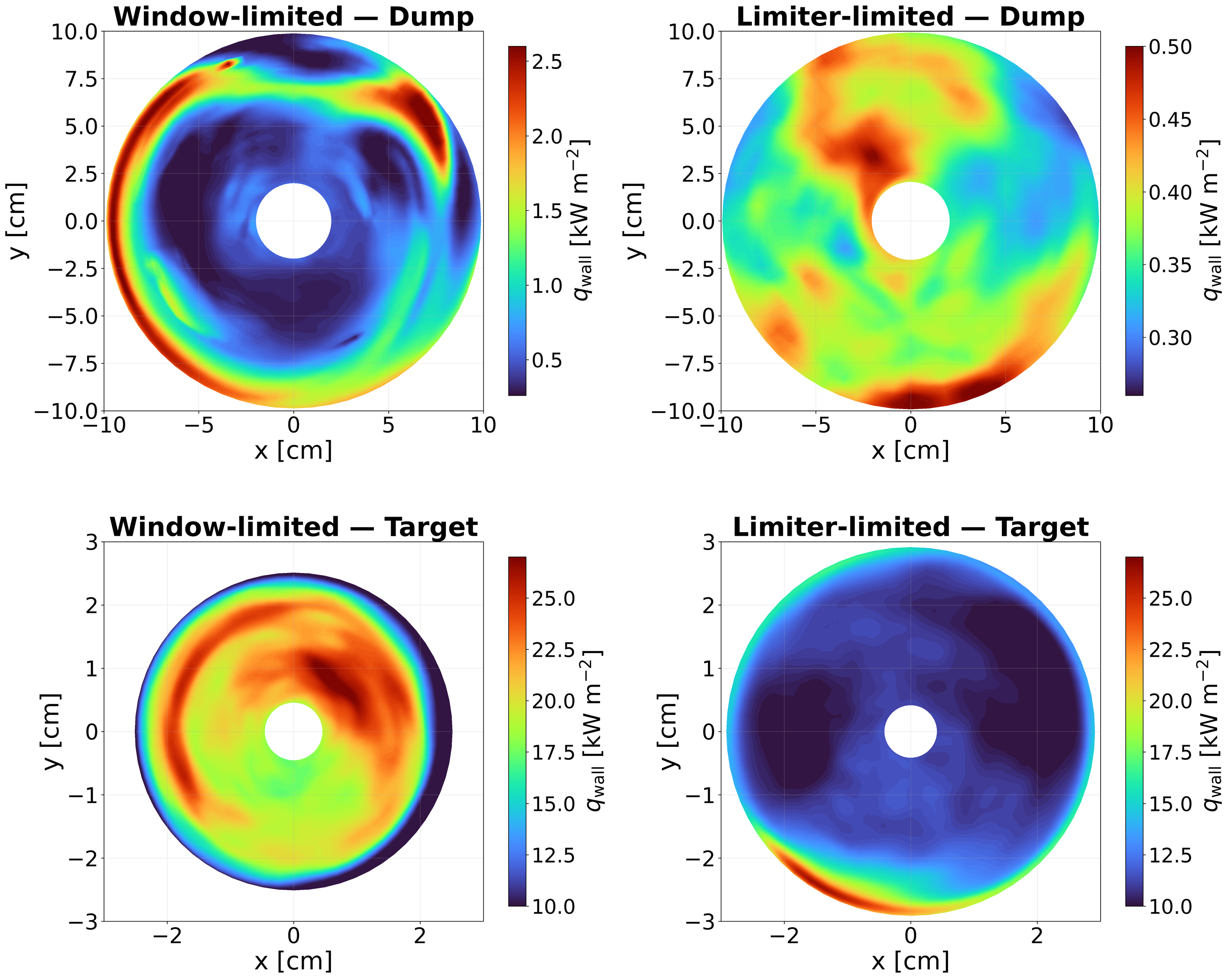}
\caption{
HERMES thermal-plasma heat-flux distributions at the
upstream dump (top) and downstream target (bottom) for
the window-limited (WL, left) and limiter-limited
(LL, right) configurations. These maps show the spatial
structure of the thermal plasma loading; integrated
boundary powers are summarized in
Table~\ref{tab:hermes_surface_loads}.
}
\label{fig:dump_target_heatflux}
\end{figure*}

The HERMES solution also estimates how plasma energy is distributed among the
modeled material boundaries. Figure~\ref{fig:dump_target_heatflux} shows the
thermal plasma loading at the upstream dump and downstream target, and
Table~\ref{tab:hermes_surface_loads} the boundary-integrated power. The
\emph{penalty region} is the aggregate of the masked PFC boundaries in the
HERMES domain; its contribution cannot presently be separated into window,
limiter, or other side-wall loads.

The magnetic configuration also reorganizes the loading of the axial end
plates. In WL the upstream dump shows a pronounced non-axisymmetric outer-band
structure, whereas the LL equilibrium gives a substantially different
footprint; the downstream target remains significantly loaded in both cases.

Table~\ref{tab:hermes_surface_loads} reports the plasma-heat contribution and the
total boundary power, which includes the energy recovered through surface
recombination and is used below to characterize material energy deposition. The
integrated HERMES heating is 14.80~kW in WL and 14.08~kW in LL, slightly below
the nominal 16~kW source.

\begin{table*}
\caption{HERMES power accounting (kW) for the WL and LL simulations, as positive
deposition magnitudes. ``Total'' includes the surface-recombination energy. The
penalty region is the aggregate of the masked PFC boundaries; ``outside diagnosed
channels'' is the HERMES heating not contained in the diagnosed radiation and
boundary terms.}
\label{tab:hermes_surface_loads}
\centering
\footnotesize
\setlength{\tabcolsep}{8pt}
\begin{tabular}{lcccc}
\hline
 & \multicolumn{2}{c}{WL} & \multicolumn{2}{c}{LL} \\
Quantity (kW) & Plasma heat & Total & Plasma heat & Total \\
\hline
HERMES heating integral & 14.80 & 14.80 & 14.08 & 14.08 \\
Penalty-region PFCs & 0.76 & 2.36 & $\sim0$ & 0.61 \\
Upstream dump & 0.36 & 0.95 & 0.47 & 1.15 \\
Downstream target & 0.23 & 0.68 & 0.21 & 0.60 \\
\hline
Diagnosed boundary deposition & 1.35 & 3.99 & 0.68 & 2.36 \\
Ionization radiation & -- & 7.45 & -- & 7.59 \\
Recombination radiation & -- & 0.05 & -- & 0.01 \\
\hline
Outside diagnosed channels & -- & 3.30 & -- & 4.12 \\
Fraction of heating (\%) & -- & 22.3 & -- & 29.2 \\
\hline
\end{tabular}
\end{table*}

The largest configuration dependence is in the penalty-region PFC loading,
which falls from 2.36~kW in WL to 0.61~kW in LL (about 74\%), consistent with
the suppression and localization of the broad WL window pattern in
Fig.~\ref{fig:window_heat_map}. Because it aggregates several masked PFC
boundaries, this power cannot be assigned uniquely to the window. The axial
end-plate powers change much less: the dump receives 0.95 and 1.15~kW and the
target 0.68 and 0.60~kW in WL and LL, so more power reaches the dump in both
cases. The WL-to-LL transition thus redistributes power away from the
penalty-region PFCs rather than uniformly reducing all loads.

The diagnosed boundaries sum to 3.99~kW in WL and 2.36~kW in LL. Ionization
radiation accounts for a further 7.45 and 7.59~kW, recombination radiation is
small, and 3.30~kW (22.3\%) in WL and 4.12~kW (29.2\%) in LL remain outside the
diagnosed channels. This power may reach side-wall PFCs not separately
resolved, or pass through transport or atomic-energy channels not included in
the accounting.

Charge exchange is not included self-consistently. A post-processed AMJUEL
estimate, assuming 0.1~eV neutrals that all escape directly to material
surfaces, gives upper-bound ion-energy losses of about 42.7~kW in WL and
30.6~kW in LL. These bounds should not be added to the accounting, but they
indicate that self-consistent neutral and charge-exchange transport could
substantially modify the global energy partition. The boundary powers provide
quantitative targets for a synchronized, shot-matched power-balance assessment
in Proto-Lite\cite{KumarProtoLite2026}.

\section{Coherent Dynamics and RF Mode Evolution}
\label{sec:dynamics}

\subsection{Target-plane fluctuations}
\label{sec:target_fluct}

The time-resolved HERMES solutions contain non-axisymmetric fluctuations at the
target. We decompose the relative fluctuation of the target sheath heat-flux
proxy, $\delta q_{\rm sh}=\widetilde q_{\rm sh}/\langle q_{\rm sh}\rangle_\theta$,
where the tilde denotes the deviation from the azimuthal mean and
$q_{\rm sh}\propto n_eT_e^{3/2}$ is a Bohm-sheath proxy, not a radial turbulent
heat flux, into azimuthal modes $m$ and frequencies $f$ with the convention
$\exp[i(m\theta-2\pi ft)]$. The pattern frequency at each radius follows from
angular cross-correlations (fits retained for $R^2\ge0.75$), and the pattern
velocity $r\,2\pi f_{\rm pat}$ is a phase velocity, not the bulk flow.

\begin{figure*}
\centering
\includegraphics[width=0.9\textwidth]{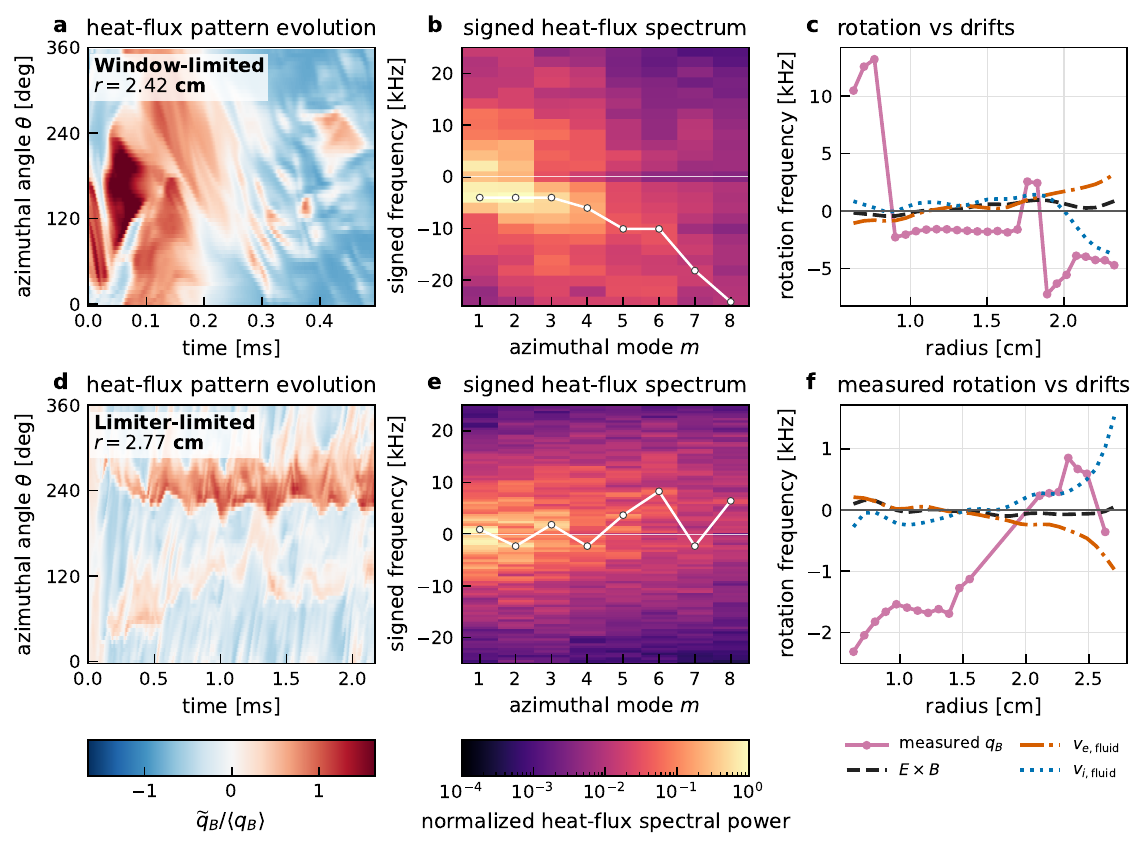}
\caption{Target sheath heat-flux fluctuations and azimuthal phase propagation
for WL (top) and LL (bottom). (a,d)~$\delta q_{\rm sh}$ versus time and azimuth
at the radii of maximum relative fluctuation, $r=2.42$ and 2.77~cm.
(b,e)~Normalized mode--frequency power; white curves trace the peak frequency at
each positive $m$, and opposite signs indicate opposite propagation directions.
(c,f)~Pattern frequency from accepted cross-correlation fits compared with
frequencies from the time-averaged $E\times B$, electron-fluid, and ion-fluid
velocities.}
\label{fig:target_heatflux_rotation_drifts}
\end{figure*}

In WL the relative RMS fluctuation is 0.30 (0.22 in LL). The WL spectrum has a
mainly single-direction ridge, with the strongest component at $|m|=2$ near
4~kHz and about 62\% of the non-axisymmetric power at $|m|\le2$. The LL spectrum
peaks at $|m|=1$ near 0.9~kHz, with about 58\% of the power at $|m|\le2$. With
spectral resolutions of 2.02 and 0.46~kHz these are characteristic frequencies,
not resolved mode frequencies. The propagation is not a rigid rotation, for which
$f_m/m$ would be independent of $m$: a rigid fit gives a weighted $R^2\simeq0.79$
in WL (0.88 with a dispersive term) and 0.21 in LL. The pattern frequency
varies strongly and changes sign with radius: in WL, 81\% of the accepted radial
bands propagate in the negative direction with a median of $-1.76$~kHz. No single
calculated drift frequency reproduces it. The $E\times B$ and electron-fluid
frequencies match the sign of the pattern frequency in only 19\% of the WL bands,
and the ion-fluid frequency in 46\% (with an RMS error of about 5~kHz); in LL the
ion-fluid frequency agrees in sign in 89\% of the bands (RMS error 1.28~kHz) but
underpredicts the magnitude. The fluctuations are therefore radially sheared,
dispersive, and configuration dependent, with intrinsic phase propagation rather
than passive advection (Fig.~\ref{fig:target_heatflux_rotation_drifts}). The
diagnostics do not identify the instability, and the electrostatic HERMES model
cannot assess electromagnetic modes; these are model predictions, not validated
measurements.

\subsection{RF mode evolution and handedness}
\label{sec:rf_modes}

The RF field and the plasma evolve together in the COMSOL--HERMES iteration:
changes in density, temperature and collisionality update the cold-plasma
dielectric tensor, and with it the RF absorption and the azimuthal mode
spectrum.

\begin{figure*}
\centering
\begin{minipage}[t]{0.62\textwidth}
\centering
{\small (a) WL}\\[1pt]
\figorbox{width=\linewidth}{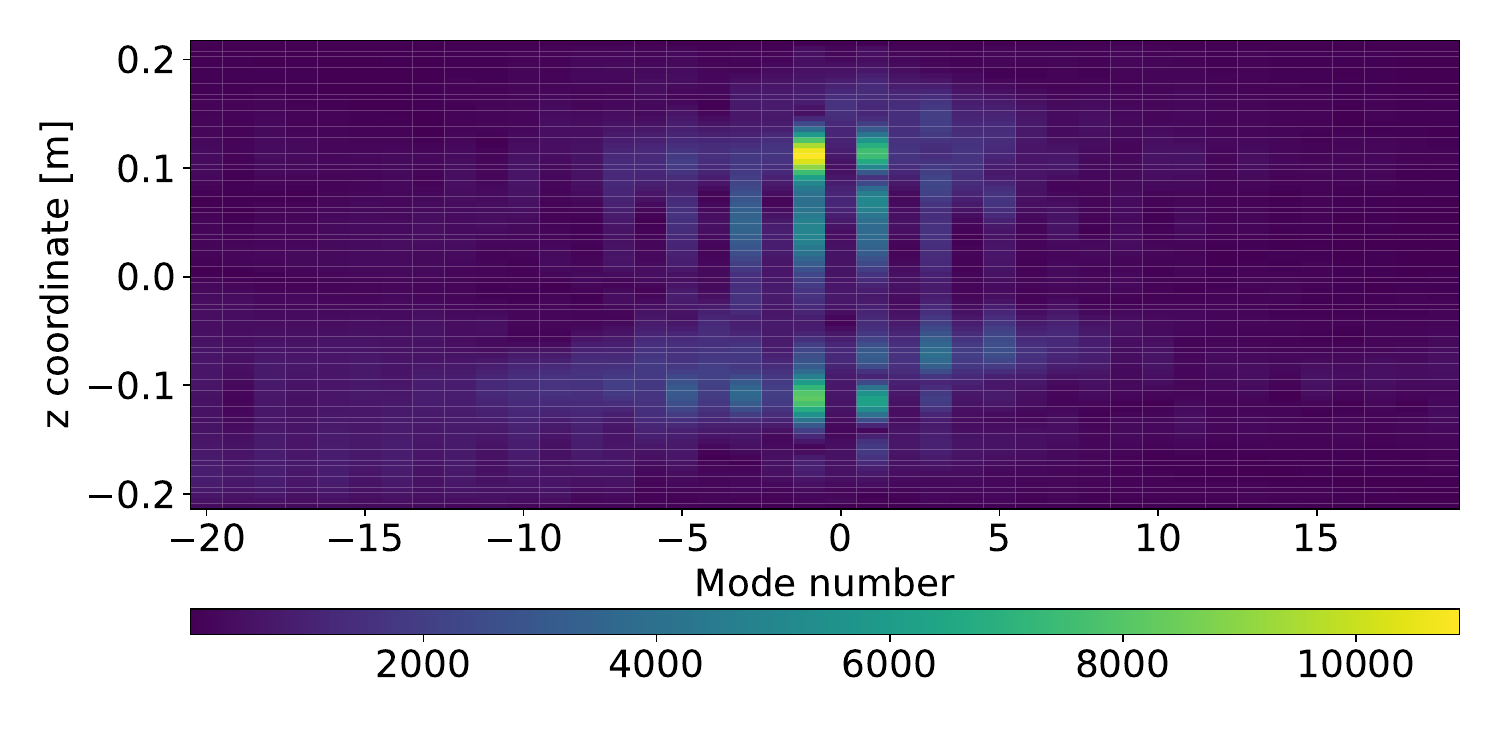}\\[4pt]
{\small (b) LL}\\[1pt]
\figorbox{width=\linewidth}{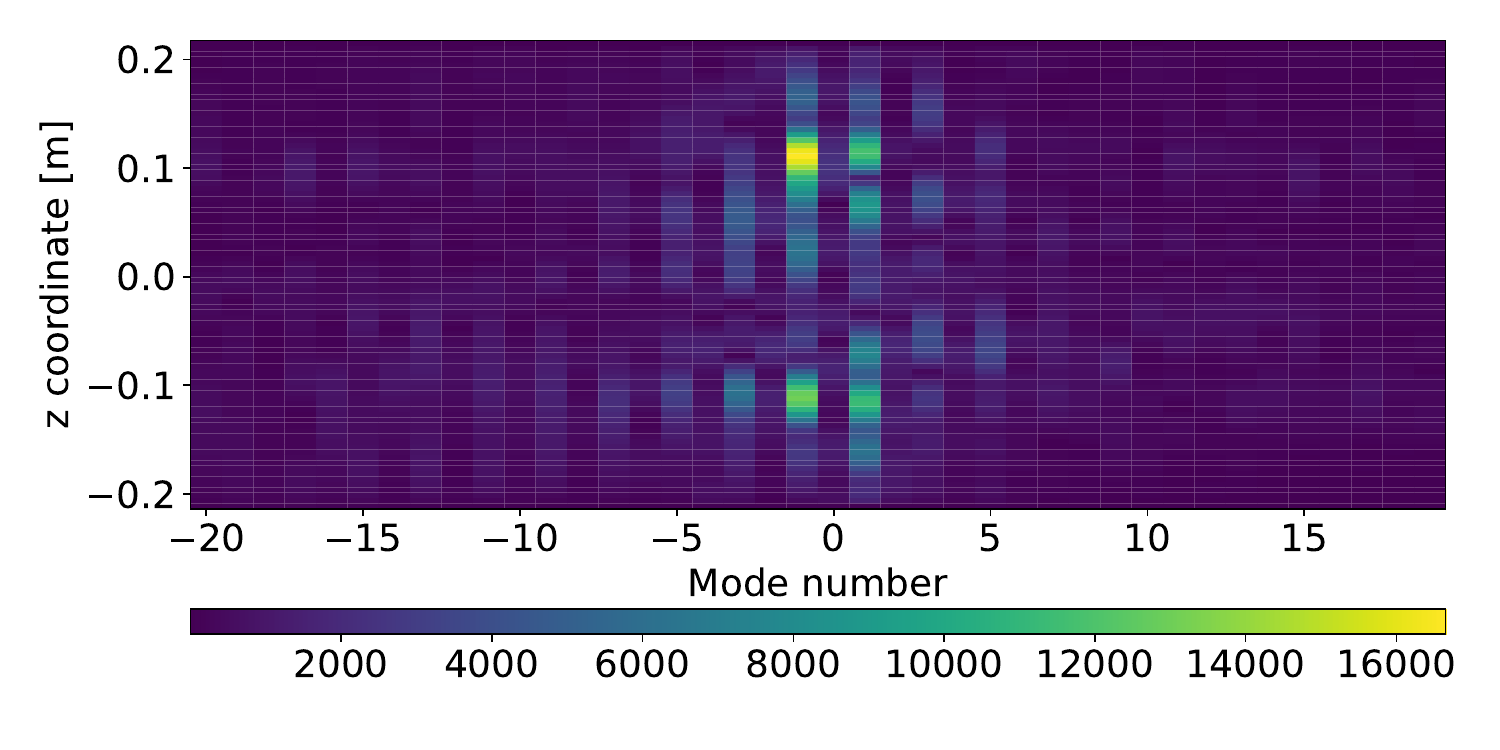}
\end{minipage}
\caption{Azimuthal Fourier amplitude $|E_m|$ of the RF electric field versus
mode number $m$ and axial position $z$, for the (a) window-limited and
(b) limiter-limited configurations. Both are dominated by $m=\pm1$ harmonics of
comparable amplitude, with the $m=-1$ component about 1.4 times the $m=+1$
component at the strongest axial planes, and weaker odd harmonics.}
\label{fig:azspec}
\end{figure*}

Earlier three-dimensional COMSOL calculations with prescribed low-density
Proto-MPEX plasmas gave a strong handedness preference, with the RF spectrum
dominated by a single sign of $m$ \cite{Tierens:2026}. The lowest fast-wave helicon
eigenmode with $m>0$ appears at much lower density than its $m<0$ partner,
whereas at higher density successive eigenmodes occur as nearly degenerate
$\pm m$ pairs and the spectrum becomes insensitive to the sign of $m$. The
self-consistent solutions reach edge densities near $10^{19}$~m$^{-3}$ in both
configurations, and the azimuthal Fourier spectrum of the RF electric field
(Fig.~\ref{fig:azspec}) is dominated by $m=\pm1$ harmonics, with $|E_{-1}|$
about 1.4 times $|E_{+1}|$ at the strongest axial planes in both configurations
and weaker odd harmonics. A residual handedness remains, but it is weaker than
in the low-density calculation. The higher axisymmetric density is the most
direct explanation.

\begin{figure*}
\centering
\begin{minipage}[t]{0.33\textwidth}\centering
{\small (a) WL}\\[1pt]
\figorbox{width=\linewidth}{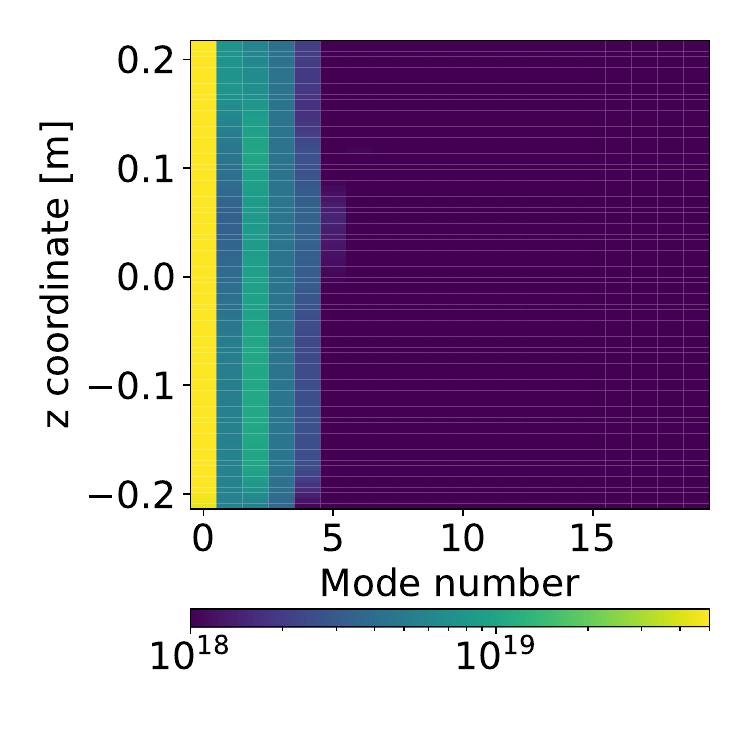}
\end{minipage}\hspace{0.04\textwidth}
\begin{minipage}[t]{0.33\textwidth}\centering
{\small (b) LL}\\[1pt]
\figorbox{width=\linewidth}{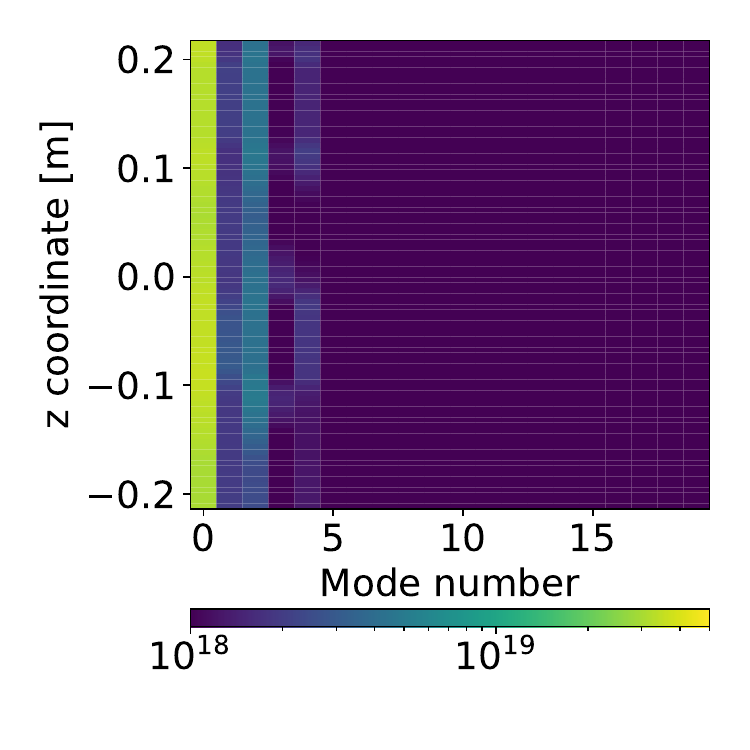}
\end{minipage}
\caption{Azimuthal Fourier amplitude of the edge electron density (m$^{-3}$,
logarithmic scale) versus mode number $m$ and axial position $z$ for the
(a) window-limited and (b) limiter-limited configurations. The density is
dominated by $m=0$; the largest non-axisymmetric component is $m=2$, about
10--20\% of the $m=0$ amplitude.}
\label{fig:azspecNe}
\end{figure*}

A second, symmetry-allowed channel is linear coupling of $m=+1$ and $m=-1$ by a
density perturbation with $\Delta m=2$. The edge density is dominated by $m=0$,
with the largest non-axisymmetric component at $m=2$, about 10--20\% of the
$m=0$ amplitude (Fig.~\ref{fig:azspecNe}). Its mode number matches the dominant
$|m|=2$ target structure in WL, but not the dominant $|m|=1$ structure in LL
(Section~\ref{sec:target_fluct}). For
nearly degenerate branches the
helicity-mixing angle scales as
$\tan2\alpha\sim2|C_{+1,-1}|/|\omega^{\rm RF}_{+1}-\omega^{\rm RF}_{-1}|$,
so even a small perturbation can mix them. The modest $m=\pm2$ amplitude
therefore does not exclude this channel, and the present runs cannot separate
it from the density effect.

Isolating it requires supplying the RF calculation in turn with an $m=0$
background, an $m=0,\pm2$ reconstruction, and the full three-dimensional state
at fixed axisymmetric density and temperature, and comparing the $m=+1$ to
$m=-1$ RF power ratios. However, from the present results, the higher density is the primary
explanation for the reduced handedness, and $m=\pm2$ coupling is a plausible
secondary mechanism that could also contribute to the residual asymmetry between
$m=-1$ and $m=+1$.

\section{Discussion}
\label{sec:discussion}

\subsection{Self-Consistent Reconstruction and DLP Constraint}
\label{sec:integrated_interpretation}

The principal result is a self-consistent three-dimensional RF--plasma
reconstruction in which collisional absorption modifies the plasma state, and
the resulting density, temperature, and collisionality feed back on the
dielectric response. The rapid decay of the outer-iteration residuals
demonstrates convergence for both configurations.

The experimental comparisons constrain different aspects of the reconstructed
state. The DLP profile shows that the calculated density has the same order of
magnitude and principal radial variation as the measurement. The calculated
electron temperature follows the measured trend but is about a factor of 1.5
lower at the center which can possibly be tuned with a source power scan.

\subsection{Window and Boundary Heat Loading}
\label{sec:discussion_window}

The window comparison tests the edge-plasma and surface-interaction models.
The dense HERMES edge plasma supplies substantial ion flux to magnetically
accessible regions. Consequently, the window load depends on the overlap
between plasma supply and sheath acceleration, rather than on $V_{\rm RF}$
alone. More than 90\% of the modeled integrated load is due to the
thermal sheath; the RF sheath adds a localized ion-energy gain.

The measured hot spots lie near the $\psi_N$ minimum, whereas the largest
$V_{\rm RF}$ follows the antenna field near the current straps and does not
systematically coincide with the hot spots. The limiter changes the overlap
between plasma supply and window access. In WL, the limiting flux surface
reaches the window and the heating footprint is broad. In LL, the limiter
removes part of the window-connected plasma, and the footprint is more
localized. The integrated window load decreases from 34.7 to 23.2~kW (33\%),
while the peak flux remains nearly unchanged, indicating a reduction and
redistribution of the heated area.

The HERMES boundary-power accounting is consistent with this interpretation.
Penalty-region PFC loading decreases by 74\% (from 2.36 to 0.61~kW), whereas
dump and target powers change little: 0.95 and 1.15~kW at the dump, and 0.68
and 0.60~kW at the target, for WL and LL, respectively. These results indicate
redistribution among surface-connected pathways rather than a uniform decrease
in power loading.

\subsection{Fluctuations, RF Handedness, and Impurity Transport}
\label{sec:impurity_timescales}

The target-plane fluctuations described in Section~\ref{sec:target_fluct} are
model predictions. They have dominant modes of $|m|=2$ near 4~kHz in WL and
$|m|=1$ near 0.9~kHz in LL, with radially sheared, dispersive propagation that
cannot be represented by a single drift frequency. These are characteristic
frequencies at the present spectral resolution. The model cannot identify the
instability or assess electromagnetic modes.

The RF spectrum in Section~\ref{sec:rf_modes} shows comparable $m=\pm1$
harmonics, with $|E_{-1}|$ about 1.4 times $|E_{+1}|$. This weakens the
handedness preference found in the low-density calculation. The higher
axisymmetric density is the most direct explanation; coupling through the
$m=\pm2$ density component is a secondary possibility that the present runs
cannot distinguish.

For plasma--material interaction, the relevant question is how azimuthal flow
and these fluctuations affect impurities released upstream. Table
\ref{tab:timescales} compares estimated time scales for impurities sputtered
from the window and limiter ($z\approx1.7$--2.0~m) and transported to the
target ($z=4.11$~m), a distance of $L\approx2.1$--2.4~m. The estimates assume
$n_e\approx3\times10^{19}$--$10^{20}$~m$^{-3}$ and
$T_e=T_i\approx2$--3~eV, with $T_e$ reaching about 5~eV in a thin edge layer
at the window. These conditions give $c_s\approx1.5\times10^4$~m~s$^{-1}$.
The values are order-of-magnitude estimates based on these assumptions.

\begin{table*}
\caption{\label{tab:timescales}Heuristic time-scale estimates for impurity
transport from the window and limiter region to the target.}
\centering
\footnotesize
\begin{tabular}{@{}p{0.25\textwidth}p{0.2\textwidth}p{0.5\textwidth}@{}}
\hline
Process & Estimate & Basis \\
\hline
Ionization time of sputtered atoms, $\tau_{\rm ion}$
& 1--10~$\mu$s (mean free path of a few cm)
& $\langle\sigma v\rangle\approx10^{-14}$--$10^{-13}$~m$^3$s$^{-1}$,
$n_e\approx3\times10^{19}$~m$^{-3}$, atoms at 5--20~eV \\

Slowing-down time on D$^+$, $\tau_{\rm s}$
& 5--100~$\mu$s
& Spitzer-type friction for Al or Fe, $T_i=1$--2~eV,
$n=10^{18}$--$10^{19}$~m$^{-3}$ \\

Parallel transit time, $\tau_\parallel$
& 0.15--0.3~ms
& $L/(M c_s)$, $M=0.5$--1 \\

Turbulence period, $\tau_{\rm turb}$
& 0.25~ms (WL), 1.1~ms (LL)
& $1/f$ for 4 and 0.9~kHz \\

Pattern revolution period
& $\approx0.6$~ms (WL)
& $1/|f_{\rm pat}|$, with median $f_{\rm pat}=1.76$~kHz \\

Cross-field transport time, $\tau_\perp$
& 0.2--2~ms
& $a^2/D_\perp$, $a=2.5$~cm,
$D_\perp=0.3$--3~m$^2$s$^{-1}$ (classical to Bohm) \\

IR frame time
& 10--20~ms
& Typical IR-camera frame times \\
\hline
\end{tabular}
\end{table*}

The estimated hierarchy is
$\tau_{\rm ion}\ll\tau_{\rm s}\ll\tau_\parallel\sim\tau_{\rm turb}
\sim\tau_\perp\ll\tau_{\rm IR}$.
Three implications follow.

First, atoms sputtered from the window by the RF sheath are energetic and
have an ionization mean free path of a few centimetres. They can therefore
penetrate toward the plasma column before ionizing. The resulting ions are
then entrained by the D$^+$ flow within about 0.1~ms. Their radial drift is
set by classical collisional transport, whose terms scale with
$\nabla n_e/n_e$ and $-\nabla T_e/T_e$ \cite{Beers:2021}. In the HERMES
profiles, density falls from about $10^{20}$~m$^{-3}$ on axis to about
$3\times10^{19}$~m$^{-3}$ at the window radius, while $T_e$ rises toward a
thin edge layer at approximately 5~eV, compared with 2--3~eV in the column.
Both the density and temperature gradients drive impurities toward the axis
\cite{Beers:2021}. The impurities can then reach the target through parallel
flow, with weak cross-field transport, consistent with the centrally peaked
radial impurity deposition measured at the target \cite{Beers:2021}.

Second, the transit time is comparable to one turbulence period in WL
($\tau_\parallel f\approx0.6$--1.2) and shorter in LL
($\approx0.1$--0.3). Impurities may therefore sample the evolving
non-axisymmetric structure during transit. If the azimuthal advection
frequency is of the order of the pattern frequency, 1--2~kHz, the estimated
azimuthal displacement is $2\pi f\tau_\parallel\approx1$--3~rad. The pattern
frequency is a phase velocity, not the plasma flow velocity, so this is an
upper-scale estimate. The displacement should be evaluated using the
calculated $E\times B$ and diamagnetic flows.

Third, cross-field diffusion during transit attenuates an azimuthal mode $m$
by approximately $\exp(-m^2\tau_\parallel/\tau_\perp)$. Across the quoted
ranges, the estimated attenuation factors are roughly 0.2--0.9 for $m=1$
and 0--0.7 for $m=2$. The lowest modes should therefore survive best.

The target deposition should consequently retain a centrally peaked radial
profile while also being azimuthally asymmetric, unlike the axisymmetric
distribution assumed in many transport models. It should reflect the
stationary source asymmetry, including window hot spots and the
antenna-correlated sheath, mapped along flux tubes and twisted azimuthally by
advection. Higher-$m$ structure should be smoothed more strongly. Over an
exposure lasting seconds, the rotating $m=1$--2 component should average out
and contribute mainly to broadening, whereas a fast diagnostic could resolve
modulation at the turbulence frequency.

These estimates depend on $T_e$, $D_\perp$, $M$, and impurity species. A
time-dependent impurity-transport analysis using HERMES fields within the
STRIPE framework is planned to quantify radial and azimuthal transport.
These effects will also be tested and quantified on Proto-Lite.

\subsection{Physics Required for Quantitative Surface Loading}
\label{sec:quantitative_window_loading}

Hot-spot positions, widths, and amplitudes are not reproduced
quantitatively. The largest discrepancy occurs near grazing incidence, where
the reduced wall model suppresses the flux as $B_r\rightarrow0$, although
finite deposition remains in the experiment. Finite ion Larmor orbits,
cross-field transport, RF-modified ion trajectories, nonlocal sheath fields,
and three-dimensional particle--surface incidence are absent from the local
fluid approximation. These effects could broaden the footprint and populate
surfaces inaccessible to a field-aligned projection.

Future work should evaluate perpendicular particle and energy fluxes directly
from HERMES and couple them to a kinetic sheath model to obtain the ion
energy--angle distributions needed to predict heating, sputtering, and
erosion.

Recycling and charge-exchange neutrals can redistribute particles and energy
across flux surfaces, while radiation provides a non-field-aligned loss
channel. The charge-exchange bounds discussed in Section~\ref{sec:power_balance}
could substantially change the inferred energy partition. A self-consistent
neutral treatment coupled to HERMES, using Monte Carlo codes such as EIRENE
\cite{Reiter2005_EIRENE} or DEGAS2 \cite{Stotler2007_DEGAS2}, is planned.
This treatment will also support a more complete power-balance analysis for
Proto-Lite and MPEX.

\subsection{Requirements for Quantitative Validation}
\label{sec:model_limitations}

Several factors limit absolute model--experiment comparisons. First, the
prescribed 16~kW is effective absorbed heating power, not injected RF power.
The HERMES heating integrals (14.80 and 14.08~kW) do not resolve every
channel, so the independently normalized window maps test morphology rather
than calorimetry.

Second, WL and LL do not constitute a controlled topology scan. Differences
between their reconstructed states therefore cannot be attributed uniquely to
limiter interception (Section~\ref{sec:experiment}).

Third, pointwise hot-spot comparisons are sensitive to the registration of
the magnetic equilibrium, antenna, and window geometries. This includes the
2~cm displacement of the IR window center from the antenna center, applied in
Fig.~\ref{fig:window_heat_map}, and a possible 5~mm upward shift of the
antenna. Registration between the IR and COMSOL coordinate systems may also
affect individual feature locations. However, registration alone cannot
explain differences in footprint width and the number of hot spots.

\subsection{Proto-Lite Validation and Relevance to MPEX}
\label{sec:protolite_validation}

Proto-Lite provides a controlled setting for helicon-only tests of the
methodology. The key measurement is a synchronized, shot-matched power balance
that combines forward RF power with simultaneous plasma and surface
diagnostics. It should include absolute heat-flux measurements at the window,
limiter, dump, and target, because the calculations predict substantial
redistribution among these components \cite{KumarProtoLite2026}.

Matched magnetic-field scans could establish whether changes in window loading
are accompanied by changes at the limiter, dump, and target. They could also
help separate LUFS termination effects from field-strength and mirror-ratio
effects. Density and temperature measurements would constrain the plasma
state, while spectroscopy, bolometry, and neutral diagnostics would measure
radiative and neutral energy transport.

Validation should proceed incrementally: first constrain the plasma state and
parallel transport; then improve wall access and kinetic-sheath physics; and
finally add cross-field transport, kinetic neutrals, radiation, and dielectric
heating as required by the measured power balance. Agreement should be judged
by absolute deposited power, footprint, and component-resolved heat loading,
rather than by peak-normalized maps alone.

Once validated, the framework could provide high-fidelity three-dimensional
backgrounds for RF-sheath, sputtering, impurity-transport, and PMI calculations within STRIPE. It could also provide the
helicon-physics basis for incorporating ECH and ICH in MPEX, along with
physics-consistent data for reduced-order \cite{BarnettDPP2026C1} and
AI-assisted models \cite{ArchibaldProtoLiteVAE} within the MPEX Digital Twin
\cite{Staebler2026_MPEX_AIDigitalTwin}.

\section{Conclusions}
\label{sec:summary}

We have established a self-consistent three-dimensional methodology for
reconstructing high-power helicon plasmas by iteratively coupling full-wave RF
propagation, collisional absorption, plasma transport, and the evolving
dielectric. The COMSOL--HERMES solutions converge for both Proto-MPEX
configurations. The reconstructed density reproduces the DLP order of magnitude
and principal radial variation, while the central electron temperature is about
a factor of 1.5 low.

The dense reconstructed edge plasma makes plasma supply a central determinant of
window loading: more than 90\% of the modeled integrated load is thermal-sheath,
and the strongest measured structures lie near the plasma-accessible $\psi_N$
minimum rather than at the largest $V_{\rm RF}$, although the RF sheath matters
locally where $V_{\rm RF}$ overlaps sufficient flux. Window heating redistributes
strongly with configuration: the measured load falls by about 33\% from WL to LL
(34.7 to 23.2~kW) with unchanged peak flux, and the model reproduces the
transition from distributed to localized loading but not individual hotspot
positions or widths. HERMES predicts a 74\% drop in penalty-region PFC loading
(2.36 to 0.61~kW) with preferential axial transport toward the dump in both
configurations (0.95 and 1.15~kW versus 0.68 and 0.60~kW at the target). The
time-dependent solutions predict coherent $|m|=2$ (4~kHz, WL) and $|m|=1$
(0.9~kHz, LL) structures with radially varying phase velocities, whose
contribution to cross-field transport remains to be established. Heuristic time scales indicate that impurity transit to the target
(0.15--0.3~ms) is comparable to the turbulence period, so the impurity deposition
there should be non-axisymmetric, which Proto-Lite can test.

The remaining discrepancies point to physics absent from the reduced treatment:
cross-field transport, finite-orbit and kinetic-sheath effects,
three-dimensional incidence, recycling and neutrals, charge exchange, radiation,
and direct dielectric heating. Shot-matched Proto-Lite measurements of plasma
profiles, RF power, and heat deposition will provide the next quantitative test,
after which these backgrounds will support RF-sheath, sputtering,
impurity-transport, and PMI modeling within STRIPE and for MPEX.
\appendix
\renewcommand{\theHsection}{appendix.\Alph{section}}
\renewcommand{\theHsubsection}{\theHsection.\arabic{subsection}}
\renewcommand{\theHsubsubsection}{\theHsubsection.\arabic{subsubsection}}
\renewcommand{\theHequation}{\theHsection.\arabic{equation}}
\renewcommand{\theHfigure}{\theHsection.\arabic{figure}}
\renewcommand{\theHtable}{\theHsection.\arabic{table}}
\section{HERMES Plasma Model Used in the Present Simulations}
\label{app:hermes}

This appendix gives a schematic summary of the HERMES model used in the
coupled COMSOL--HERMES simulations. It is not an exhaustive code
specification; the complete numerical implementation and normalization are
described in Ref.~\cite{hermes:2023}. The equations below identify the evolved
variables, source terms, boundary conditions, and numerical operators most
relevant to interpreting the present Proto-MPEX calculations.

\subsection{Governing Variables}

HERMES evolves the plasma density,
parallel electron and ion momentum,
electron and ion thermal energy,
and vorticity. Its state vector is

\begin{equation}
U
=
\left(
n,
P_{\parallel e},
P_{\parallel i},
U_e,
U_i,
\varpi
\right),
\end{equation}

with

\begin{equation}
P_{\parallel s}
=
m_sn v_{\parallel s},
\qquad
U_s
=
\frac32p_s
=
\frac32nk_BT_s .
\end{equation}

Here \(U\) is the state vector, \(\varpi\) is the plasma vorticity, \(T_s\)
is the species temperature, and \(k_B\) is the Boltzmann constant; the
remaining variables were defined in \ref{sec:hermes}.

Quasi-neutrality is assumed for a single deuterium
ion species,

\begin{equation}
n_e=n_i=n,
\qquad
i\equiv\mathrm{D}^{+} .
\end{equation}

The electrostatic potential $\phi$ is not evolved
independently but recovered from the vorticity, as
described in \ref{app:hermes_equations}.

\subsection{Drift-Reduced Braginskii Equations}
\label{app:hermes_equations}

The governing equations are written in conservative
form as

\begin{subequations}
\begin{align}
\frac{\partial n}{\partial t}
&=
-\nabla\cdot\boldsymbol{\Gamma}
+
S_n,
\\
\frac{\partial P_{\parallel s}}
{\partial t}
&=
{\cal M}_s
+
S_{P,s},
\\
\frac{\partial U_s}
{\partial t}
&=
{\cal E}_s
+
S_{E,s},
\\
\frac{\partial\varpi}
{\partial t}
&=
{\cal V},
\end{align}
\label{eq:app_compact}
\end{subequations}

where $s\in\{e,i\}$. The species flow velocity
combines the electrostatic drift and the parallel
flow,

\begin{equation}
\mathbf v_s
=
\mathbf v_E
+
\mathbf b v_{\parallel s},
\qquad
\mathbf v_E
=
\frac{\mathbf E\times\mathbf B}{B^2},
\qquad
\mathbf b
=
\frac{\mathbf B}{B},
\end{equation}

where \(\mathbf v_E\) is the electrostatic \(\mathbf E\times\mathbf B\)
drift, \(\mathbf E=-\nabla\phi\), \(\mathbf B\) is the magnetic field,
and \(\mathbf b\) is its unit vector.

The plasma particle flux is carried by the
parallel electron flow,

\begin{equation}
\boldsymbol{\Gamma}
=
n
\left(
\mathbf v_E
+
\mathbf b v_{\parallel e}
\right).
\end{equation}

The momentum operator contains

\begin{equation}
{\cal M}_s
=
-\nabla\cdot
(P_{\parallel s}\mathbf v_s)
-
\mathbf b\cdot\nabla p_s
+
Z_s e nE_\parallel
+
F_{\parallel s}
-\delta_{si}\nabla_\parallel\Pi_{\parallel i},
\end{equation}

where $Z_e=-1$, $Z_i=+1$,
$E_\parallel=-\mathbf b\cdot\nabla\phi$, and
$F_{\parallel s}$ is the collisional momentum
exchange, which enters the two fluids with opposite
signs, $F_{\parallel e}=-F_{\parallel i}\equiv F_{ei}$.
Here $\Pi_{\parallel i}$ is the Braginskii parallel
ion viscous stress and $\delta_{si}$ restricts this
term to the ion momentum equation
\cite{hermes:2023}.
For the ions, $S_{P,i}$ additionally contains the
recombination friction
$-R_{\rm rec}m_iv_{\parallel i}$.

The energy operator consists of

\begin{equation}
{\cal E}_s
=
-
\nabla\cdot
\left(
\frac32p_s\mathbf v_s
\right)
-
p_s\nabla\cdot\mathbf v_s
+
\nabla\cdot
\left(
\kappa_{\parallel s}
\mathbf{bb}\cdot\nabla T_s
\right)
+
W_s ,
\end{equation}

where $\kappa_{\parallel s}$ is the Braginskii
parallel thermal conductivity, \(\mathbf{bb}\) is the field-aligned dyad,
and $W_s$ collects the
collisional and atomic energy exchange specified in
 \ref{app:hermes_atomic}.

The electrostatic potential is recovered through the
drift-reduced current-continuity formulation. Under
the Boussinesq approximation the vorticity is

\begin{equation}
\varpi
=
\nabla\cdot
\left[
\frac{m_in_0}{B^2}
\nabla_\perp
\left(
\phi+\frac{p_i}{n_0}
\right)
\right],
\end{equation}

where $n_0$ is the density used in the polarization
operator, and its evolution is given by

\begin{equation}
{\cal V}
=
-\nabla\cdot
\left(
\varpi\mathbf v_E
\right)
+
\nabla\cdot\mathbf j_\parallel
+
\nabla\cdot\mathbf J_{ci}
+
\nabla\cdot\mathbf J_{\rm dia},
\end{equation}

with

\begin{equation}
\mathbf j_\parallel
=
\mathbf b\,en
\left(
v_{\parallel i}-v_{\parallel e}
\right)
\end{equation}

the parallel current, $\mathbf J_{ci}$ the ion
curvature current, and

\begin{align}
\mathbf J_{\rm dia}
&=
\frac{\mathbf b}{B}\times
\nabla(p_e+p_i),
\\
\nabla\cdot\mathbf J_{\rm dia}
&=
\nabla\times\left(\frac{\mathbf b}{B}\right)
\cdot\nabla(p_e+p_i)
\end{align}

the diamagnetic current contribution
\cite{hermes:2023}. The full divergence
$\nabla\cdot\mathbf j_\parallel
=B\nabla_\parallel(j_\parallel/B)$
is retained, which is essential in the strongly
varying Proto-MPEX field where the helicon mirror
ratio reaches $R_{\rm m}\simeq17$.

\subsection{Atomic Physics and RF Heating}
\label{app:hermes_atomic}

Particle sources arise through electron-impact
ionization and recombination,

\begin{align}
S_n
&=
R_{\rm iz}-R_{\rm rec},
\\
R_{\rm iz}
&=
n_en_n\langle\sigma v\rangle^{\rm iz},
\\
R_{\rm rec}
&=
n_en_i\langle\sigma v\rangle^{\rm rec}.
\end{align}

where \(R_{\rm iz}\) and \(R_{\rm rec}\) are the ionization and
recombination rates, \(n_n\) is the neutral density, and the corresponding
rate coefficients \(\langle\sigma v\rangle^{\rm iz,rec}\) are obtained from the
AMJUEL atomic database. The neutral background is
prescribed at
$n_n=1\times10^{19}$~m$^{-3}$ and
$T_n=0.1$~eV. Plasma recycling from material
surfaces is not included in the present
calculations. The AMJUEL rates assume Maxwellian
electrons. Charge exchange is omitted because a
self-consistent neutral energy equation is not
included; applying charge exchange to the fixed
$T_n=0.1$~eV background would overestimate the
plasma energy loss.

The associated energy exchange terms are

\begin{subequations}
\begin{align}
W_e
&=
W_{ei}
-
R_{\rm iz}E_{\rm iz}
+
R_{\rm rec}E_{\rm rec},
\\
W_i
&=
-W_{ei}
+
R_{\rm iz}\tfrac12m_inv_{\parallel i}^2
-
R_{\rm rec}\tfrac32k_BT_i,
\end{align}
\end{subequations}

where $E_{\rm iz}$ and $E_{\rm rec}$ are the AMJUEL
energy cost of ionization and the energy returned on
recombination, and

\begin{equation}
W_{ei}
=
3\frac{m_e}{m_i}
\frac{n}{\tau_e}
k_B
\left(
T_i-T_e
\right)
\end{equation}

is the collisional electron--ion energy exchange,
written here as a gain for the electron fluid so
that collisions redistribute energy between species
without creating net plasma energy; \(\tau_e\) is the electron collision
time.

The principal additional source introduced in the
present work is the volumetric RF heating imported
from COMSOL,

\begin{equation}
S^{\rm RF}_{E,e}
=
Q_{\rm RF}^{\rm COMSOL},
\end{equation}

where
$Q_{\rm RF}$
is the absorbed RF power density defined in
Eq.~(\ref{eq:qrf}). RF power is deposited directly
into the electron energy equation, while ions are
heated self-consistently through electron--ion
collisional energy exchange.

\subsection{Penalty Boundary and Sheath Treatment}

Material boundaries are represented using the
HERMES mask-based penalty formulation
\cite{Angot2014Penalty}.
Within the penalty region, sink terms relax the
solution toward sheath-compatible boundary values,

\begin{equation}
\left.
\frac{\partial f}{\partial t}
\right|_{\rm pen}
=
-
\frac{\chi}{\tau}
\left(
f-f_{\rm sh}
\right),
\end{equation}

where
$\chi$
is the mask function,
$\tau$
is the penalty relaxation time,
and
$f_{\rm sh}$
is the sheath boundary value. The parallel flow at
an absorbing surface is constrained by the Bohm
criterion, $v_{\parallel i}\simeq c_s$.

The plasma heat flux is evaluated using the Bohm
sheath approximation,

\begin{equation}
q_{\rm sh}
=
\gamma_{\rm sh}
n_ek_BT_ec_s,
\qquad
c_s
=
\sqrt{
\frac{k_B(T_e+T_i)}
{m_i}
},
\label{eq:qsh_app}
\end{equation}

where $\gamma_{\rm sh}$ is the total (electron plus
ion) sheath heat-transmission coefficient referenced
to $T_e$\cite{Stangeby2000}. With this convention the ion thermal
contribution is carried by $c_s$ alone and is not
counted a second time in $\gamma_{\rm sh}$. Because
HERMES evolves both electron and ion temperatures
independently, the local values of
$T_e$
and
$T_i$
are retained when evaluating the sheath heat loss
rather than imposing $T_i=T_e$.

For the helicon dielectric window,
Eq.~(\ref{eq:qsh_app}) should be interpreted as a
first-order fluid boundary approximation. RF sheath
rectification and the associated modification of the
sheath potential are represented electromagnetically
in COMSOL through the SEDL formulation but are not
imposed self-consistently in the present HERMES
boundary treatment.

The post-processed wall diagnostic used in
\ref{sec:power_balance} is distinct from
this penalty-boundary energy closure. Its adopted
$\gamma=7$ defines the reported Bohm/sheath
heat-flux proxy and is used consistently in the
surface-power analysis.

\subsection{Numerical Grid, Coupling, and Outer-Iteration Convergence}
\label{app:NGC}

The simulations employ the HERMES wide-grid
field-aligned formulation using
$64\times64\times64$ cells in the radial, parallel,
and azimuthal directions.

The radial coordinate follows magnetic-flux
surfaces, the parallel coordinate follows magnetic
field lines, and the third coordinate resolves the
azimuthal plasma structure. Separate grids are
generated for the experimentally reconstructed
WL and LL magnetic
configurations; the respective coil currents define
the magnetic equilibria and determine which flux
tubes intersect the limiter, helicon window, and
downstream target.

After each HERMES calculation reaches a
statistically stationary state, the time-averaged
electron density and electron temperature are
returned to COMSOL,

\begin{equation}
\langle f\rangle
=
\frac1{\Delta t}
\int f(t)\,dt,
\end{equation}

where \(\Delta t\) is the averaging interval. The averaged fields are used
to reconstruct the cold-plasma
dielectric tensor for the subsequent RF
calculation. The updated RF power density is then
mapped back into HERMES as the electron heating
source, completing the self-consistent
COMSOL--HERMES iteration. Convergence of the outer
iteration is quantified through

\begin{equation}
\epsilon_f^{(k)}
=
\frac{
\left\|
f^{(k+1)}-f^{(k)}
\right\|_2
}{
\left\|
f^{(k+1)}
\right\|_2
}
\end{equation}

for representative density, temperature, and
parallel heat-flux profiles. Here \(k\) indexes the outer iteration and
\(\lVert\cdot\rVert_2\) is the discrete \(L_2\) norm.

This metric assesses convergence of the
azimuthally averaged, statistically stationary
plasma state rather than equality of instantaneous
three-dimensional fields. Persistent coherent
structures and broadband fluctuations in the final
HERMES solutions are therefore treated as physical
dynamics rather than as a failure of the outer
iteration to converge.

\begin{figure}
  \centering
  \includegraphics[width=0.48\textwidth]
  {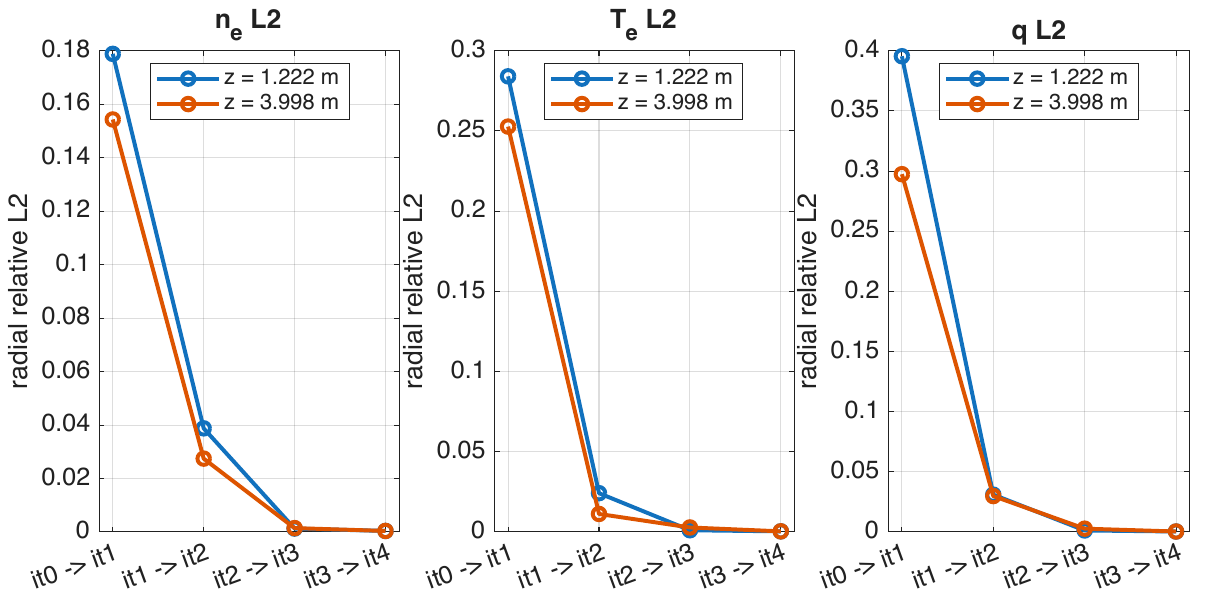}
  \caption{
  Normalized relative $L_2$ differences between successive outer
  iterations for the azimuthally averaged radial profiles of electron
  density, electron temperature, and parallel heat flux in the
  WL configuration. A linear ordinate is used because the
  final differences approach the numerical floor.
  }
  \label{fig:window_radial_l2}
  \end{figure}

\begin{figure}
  \centering
  \includegraphics[width=0.48\textwidth]
  {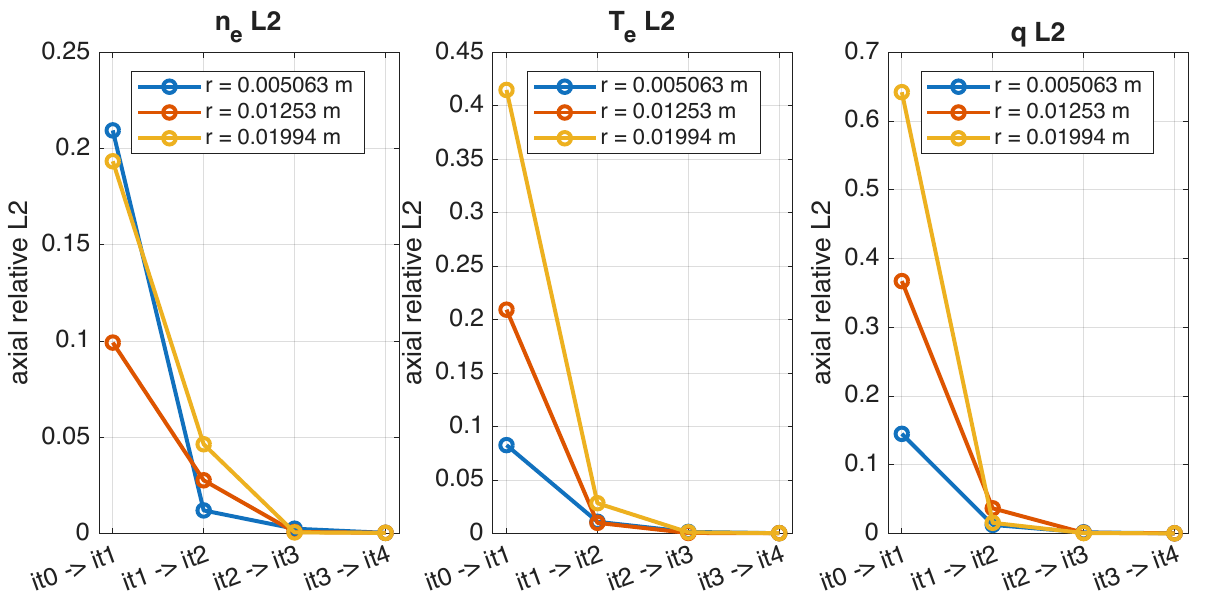}
  \caption{
  Normalized relative $L_2$ differences between successive outer
  iterations for the azimuthally averaged axial profiles of electron
  density, electron temperature, and parallel heat flux in the
  WL configuration.
  }
  \label{fig:window_axial_l2}
  \end{figure}

\begin{figure}
  \centering
  \includegraphics[width=0.48\textwidth]
  {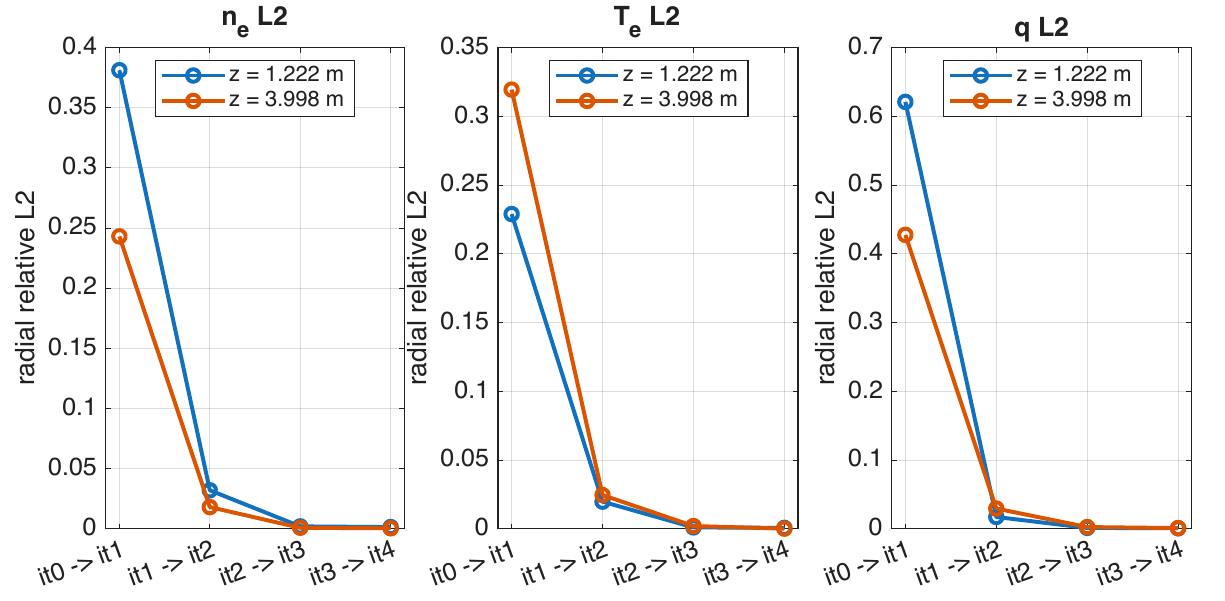}
  \caption{
  Normalized relative $L_2$ differences between successive outer
  iterations for the azimuthally averaged radial profiles in the
  LL configuration. Profiles are evaluated at the
  helicon-source plane ($z=1.222$~m) and downstream
  ($z=3.998$~m).
  }
  \label{fig:limiter_radial_l2}
  \end{figure}

\begin{figure}
  \centering
  \includegraphics[width=0.48\textwidth]
  {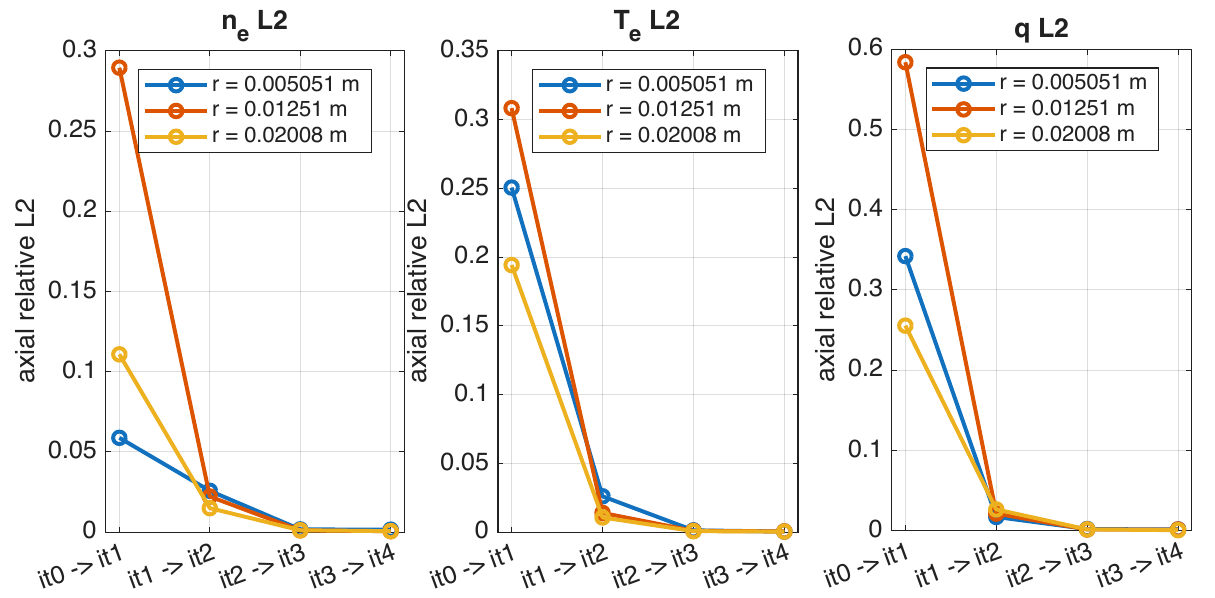}
  \caption{
  Normalized relative $L_2$ differences between successive outer
  iterations for the azimuthally averaged axial profiles in the
  LL configuration, evaluated at representative core,
  intermediate, and edge radii.
  }
  \label{fig:limiter_axial_l2}
  \end{figure}

Figures~\ref{fig:window_radial_l2}--\ref{fig:limiter_axial_l2} show the
normalized relative \(L_2\) differences between successive outer iterations
for the WL and LL configurations, discussed in Section~\ref{sec:results}.


\section*{Acknowledgments}
We thank John Caughman for his careful reading of the manuscript and helpful feedback.

This research was supported by the U.S. Department of Energy under Contract No. DE-AC05-00OR22725 and used resources of the ORNL Research Cloud Infrastructure at Oak Ridge National Laboratory, supported by the Office of Science of the U.S. Department of Energy under the same contract.
This work was performed in part under the auspices of the U.S. Department of Energy by Lawrence Livermore National Laboratory under Contract DE-AC52-07NA27344.
\section*{Data availability}
The data that support the findings of this study are available from the corresponding author upon reasonable request.
\section*{References}
\bibliographystyle{ieeetr}  
\bibliography{protompex}

\begin{thebibliography}{10}

\bibitem{rapp2020}
J.~Rapp, A.~Lumsdaine, C.~Beers, T.~Biewer, T.~Bigelow, T.~Boyd, J.~Caneses,
  J.~Caughman, R.~Duckworth, R.~Goulding, W.~Hicks, C.~Lau, P.~Piotrowicz,
  D.~West, and D.~Youchison, ``The material plasma exposure experiment: Mission
  and conceptual design,'' {\em Fusion Engineering and Design}, vol.~156,
  p.~111586, 2020.

\bibitem{Lau_2023}
C.~Lau, T.~Biewer, T.~Bigelow, J.~Caneses, J.~Caughman, R.~Goulding, J.~Rapp,
  and the MPEX~Team, ``Physical and technical basis of materials plasma
  exposure experiment from modeling and proto-mpex results*,'' {\em Nuclear
  Fusion}, vol.~63, p.~056009, mar 2023.

\bibitem{Kumar_2023}
A.~Kumar, J.~Caneses-Marin, C.~Lau, and R.~Goulding, ``Parallel transport
  modeling of linear divertor simulators with fundamental ion cyclotron
  heating*,'' {\em Nuclear Fusion}, vol.~63, p.~036004, jan 2023.

\bibitem{Chen:1997}
F.~F. Chen and D.~Arnush, ``Generalized theory of helicon waves. i. normal
  modes,'' {\em Physics of Plasmas}, vol.~4, pp.~3411--3421, 09 1997.

\bibitem{Arnush:1998}
D.~Arnush and F.~F. Chen, ``Generalized theory of helicon waves. ii. excitation
  and absorption,'' {\em Physics of Plasmas}, vol.~5, pp.~1239--1254, 05 1998.

\bibitem{Kline:2002}
J.~L. Kline, E.~E. Scime, R.~F. Boivin, A.~M. Keesee, X.~Sun, and V.~S.
  Mikhailenko, ``rf absorption and ion heating in helicon sources,'' {\em Phys.
  Rev. Lett.}, vol.~88, p.~195002, Apr 2002.

\bibitem{Barada:2012}
K.~K. Barada, P.~K. Chattopadhyay, J.~Ghosh, S.~Kumar, and Y.~C. Saxena, ``A
  linear helicon plasma device with controllable magnetic field gradient,''
  {\em Review of Scientific Instruments}, vol.~83, p.~063501, 06 2012.

\bibitem{Buttenschoen_2018}
B.~Buttenschön, N.~Fahrenkamp, and O.~Grulke, ``A high power, high density
  helicon discharge for the plasma wakefield accelerator experiment awake,''
  {\em Plasma Physics and Controlled Fusion}, vol.~60, p.~075005, may 2018.

\bibitem{Pinsker_2024}
R.~Pinsker, B.~Van~Compernolle, S.~Tang, J.~Lestz, C.~Moeller, C.~Petty,
  A.~Dupuy, J.~Squire, A.~Garofalo, M.~Porkolab, J.~Rost, S.~Baek, A.~Nagy,
  S.~Chowdhury, N.~Crocker, G.~Degrandchamp, A.~McLean, K.~Gage, A.~Marinoni,
  E.~Martin, G.~Ronchi, and the DIII-D~Team, ``First high-power helicon results
  from diii-d,'' {\em Nuclear Fusion}, vol.~64, p.~126058, oct 2024.

\bibitem{Charles:2008}
C.~Charles, R.~Boswell, P.~Alexander, C.~Costa, O.~Sutherland, L.~Pfitzner,
  R.~Franzen, J.~Kingwell, A.~Parfitt, P.-E. Frigot, J.~Del~Amo, and
  G.~Saccoccia, ``Operating the helicon double layer thruster in a space
  simulation chamber,'' {\em IEEE Transactions on Plasma Science}, vol.~36,
  no.~4, pp.~1196--1197, 2008.

\bibitem{ChangDiaz2018_VASIMR}
F.~R. Chang-D{\'i}az, J.~Squire, J.~P. Carter, A.~Corrigan, L.~Dean,
  J.~Far{\'i}as, {\em et~al.}, ``An overview of the
  {VASIMR}\textsuperscript{\textregistered} engine,'' in {\em 2018 Joint
  Propulsion Conference}, (Cincinnati, Ohio, USA), p.~4416, July 2018.
\newblock AIAA Paper 2018-4416.

\bibitem{Thakur:2021}
S.~C. Thakur, M.~J. Simmonds, J.~F. Caneses, F.~Chang, E.~M. Hollmann, R.~P.
  Doerner, R.~Goulding, A.~Lumsdaine, J.~Rapp, and G.~R. Tynan, ``Pisces-rf: a
  liquid-cooled high-power steady-state helicon plasma device,'' {\em Plasma
  Sources Science and Technology}, vol.~30, p.~055014, may 2021.

\bibitem{Dhamale:2024}
G.~Dhamale, M.~J. Baldwin, M.~S. Islam, A.~Kumar, H.~M. Meyer, D.~Nishijima,
  L.~Nuckols, M.~I. Patino, W.~Tierens, G.~R. Tynan, and J.~Rapp, ``Impurity
  transport in pisces-rf*,'' {\em Plasma Physics and Controlled Fusion},
  vol.~66, p.~095015, aug 2024.

\bibitem{Rapp:2024}
J.~Rapp, M.~J. Baldwin, C.~J. Beers, T.~S. Bigelow, J.~B.~O. Caughman, R.~H.
  Goulding, A.~Kumar, and C.~Lau, ``Research and development to reduce impurity
  production and transport of the impurities to the target in linear plasma
  devices using helicon plasma sources,'' {\em IEEE Transactions on Plasma
  Science}, vol.~52, no.~9, pp.~3885--3891, 2024.

\bibitem{Goulding:2017}
R.~H. Goulding, J.~B.~O. Caughman, J.~Rapp, T.~M. Biewer, T.~S. Bigelow, I.~H.
  Campbell, J.~F. Caneses, D.~Donovan, N.~Kafle, E.~H. Martin, H.~B. Ray, G.~C.
  Shaw, and M.~A. Showers, ``Progress in the development of a high power
  helicon plasma source for the materials plasma exposure experiment,'' {\em
  Fusion Science and Technology}, vol.~72, no.~4, pp.~588--594, 2017.

\bibitem{Caneses:2021}
J.~F. Caneses~Marin, C.~J. Beers, S.~Chakraborty~Thakur, M.~J. Simmonds, R.~H.
  Goulding, C.~Lau, J.~B.~O. Caughman, T.~M. Biewer, S.~Meitner, J.~Rapp, and
  G.~Tynan, ``Characterizing the plasma-induced thermal loads on a 200 kw
  light-ion helicon plasma source via infra-red thermography,'' {\em Plasma
  Sources Science and Technology}, vol.~30, no.~7, p.~075022, 2021.

\bibitem{Tierens:2026}
W.~Tierens, A.~Kumar, J.~Nichols, J.~Lore, R.~Goulding, E.~Unterberg, C.~Lau,
  G.~Urbanczyk, and R.~Diab, ``Helicon edge heating in proto-{MPEX}:
  azimuthally resolved {RF} modeling,'' {\em Physics of Plasma}, vol.~33,
  p.~053506, 2026.

\bibitem{Piotrowicz:2018a}
P.~A. Piotrowicz, J.~F. Caneses, D.~L. Green, R.~H. Goulding, C.~Lau, J.~B.~O.
  Caughman, J.~Rapp, and D.~N. Ruzic, ``Helicon normal modes in proto-mpex,''
  {\em Plasma Sources Science and Technology}, vol.~27, no.~5, p.~055016, 2018.

\bibitem{Piotrowicz:2018:PoP}
P.~A. Piotrowicz, J.~F. Caneses, M.~A. Showers, D.~L. Green, R.~H. Goulding,
  J.~B.~O. Caughman, T.~M. Biewer, J.~Rapp, and D.~N. Ruzic, ``Direct
  measurement of the transition from edge to core power coupling in a light-ion
  helicon source,'' {\em Physics of Plasmas}, vol.~25, no.~5, 2018.

\bibitem{Islam:2023}
M.~S. Islam, J.~D. Lore, C.~Lau, and J.~Rapp, ``Analysing the effects of
  heating and gas puffing in proto-mpex helicon and auxiliary heated
  plasmas*,'' {\em Plasma Physics and Controlled Fusion}, vol.~65, p.~095020,
  aug 2023.

\bibitem{COMSOL_Multiphysics}
``{COMSOL Multiphysics{\textregistered}, Version 6.4}.''
  \url{https://www.comsol.com}.

\bibitem{Rapp:2019}
J.~Rapp, L.~W. Owen, J.~Canik, J.~D. Lore, J.~F. Caneses, N.~Kafle, H.~Ray, and
  M.~Showers, ``{Radial transport modeling of high density deuterium plasmas in
  proto-MPEX with the B2.5-Eirene code},'' {\em Physics of Plasmas}, vol.~26,
  p.~042513, 04 2019.

\bibitem{hermes:2023}
B.~Dudson, M.~Kryjak, H.~Muhammed, P.~Hill, and J.~Omotani, ``Hermes-3:
  Multi-component plasma simulations with bout++,'' {\em Computer Physics
  Communications}, vol.~296, 2024.

\bibitem{Larson2026MPEXResearchPlan}
J.~Larson {\em et~al.}, ``The current mpex research plan and preparation for
  transition to operations,'' in {\em 2026 Proceedings of the Technology of
  Fusion Energy (TOFE)}, 2026.

\bibitem{Biewer:2026}
T.~M. Biewer, J.~B.~O. Caughman, G.~D. Dhamale, K.~Fujii, C.~Johnson,
  J.~Larson, Y.~Wang, and E.~A. Unterberg, ``Overview of the diagnostic suite
  for the proto-lite experiment,'' {\em Review of Scientific Instruments},
  vol.~97, p.~103523, 10 2026.

\bibitem{KumarProtoLite2026}
A.~Kumar, W.~Tierens, J.~Caughman, G.~Dhamale, J.~Larson, S.~Lee, T.~Biewer,
  J.~Nichols, G.~Staebler, and E.~Unterberg, ``Experimental investigation of
  magnetic-field-dependent edge-to-core heating and transport in proto-lite.''
  Manuscript to be submitted to Physics of Plasmas, 2026.

\bibitem{Staebler2026_MPEX_AIDigitalTwin}
G.~Staebler, R.~Barnett, M.~Cianciosa, R.~Juneja, A.~Kumar, W.~Tierens,
  M.~Yang, C.~Hauck, R.~Archibald, P.~Seleson, S.~Reeve, B.~Dudson, and
  V.~Geyko, ``Mpex ai digital twins,'' 2026.
\newblock arXiv:2605.09205 [physics.plasm-ph].

\bibitem{Showers_2018}
M.~Showers, P.~A. Piotrowicz, C.~J. Beers, T.~M. Biewer, J.~Caneses, J.~Canik,
  J.~B.~O. Caughman, D.~C. Donovan, R.~H. Goulding, A.~Lumsdaine, N.~Kafle,
  L.~W. Owen, J.~Rapp, and H.~Ray, ``Power accounting of plasma discharges in
  the linear device proto-mpex*,'' {\em Plasma Physics and Controlled Fusion},
  vol.~60, p.~065001, apr 2018.

\bibitem{kumar:2025}
A.~Kumar, W.~Tierens, T.~Younkin, C.~Johnson, C.~Klepper, A.~Diaw, J.~Lore,
  A.~Grosjean, G.~Urbanczyk, J.~Hillairet, P.~Tamain, L.~Colas, C.~Guillemaut,
  D.~Curreli, S.~Shiraiwa, N.~Bertelli, and t.~W. Team, ``Integrated modeling
  of rf-induced tungsten erosion at icrh antenna structures in the west
  tokamak*,'' {\em Nuclear Fusion}, vol.~65, p.~076039, 2025.

\bibitem{kumar_rfppc_2025}
{Kumar, Atul}, {Tierens, Wouter}, {Younkin, Tim}, {Johnson, Curt}, {Klepper, C.
  Christopher}, {Diaw, Abdou}, {Lore, Jeremy}, {Grosjean, Alex}, {Urbanczyk,
  Guillaume}, {Hillairet, Julien}, {Tamain, Patrick}, {Colas, Laurent},
  {Guillemaut, Christophe}, {Curreli, Davide}, {Shiraiwa, Syun’ichi},
  {Bertelli, Nicola}, and {The WEST Team}, ``Analysis of rf sheath-driven
  tungsten erosion at rf antenna in the west tokamak,'' {\em EPJ Web Conf.},
  vol.~346, p.~01004, 2026.

\bibitem{Kumar2026_DIIID_Helicon}
A.~Kumar, D.~Nath, W.~Tierens, J.~D. Lore, R.~Wilcox, G.~Ronchi, M.~Shafer,
  A.~Y. Joshi, O.~Sahni, M.~S. Shephard, B.~Van~Compernolle, R.~I. Pinsker,
  A.~Demby, and O.~Schmitz, ``Understanding carbon sourcing and transport
  originating from the helicon antenna surfaces during high-power helicon
  discharge in diii-d tokamak,'' {\em arXiv e-prints}, vol.~arXiv:2601.14471,
  2026.

\bibitem{Urbanczyk2026}
G.~Urbanczyk, A.~Kumar, W.~Tierens, R.~Diab, C.~Johnson, L.~Colas, J.~Gunn,
  S.~Shiraiwa, N.~Bertelli, V.~Bobkov, L.~Tsowemoo, and J.~Moritz, ``Erosion,
  migration and redeposition of w impurity on icrf antenna in high vs low
  density regimes,'' {\em Nuclear Fusion}, 2026.
\newblock Submitted.

\bibitem{kumar:2026:ITER}
A.~Kumar, D.~Nath, W.~Tierens, J.~D. Lore, A.~Pshenov, T.~Wauters, A.~Galvan,
  D.~Curreli, S.~Shiraiwa, N.~Bertelli, G.~Urbanczyk, S.~Brezinsek, O.~Sahni,
  M.~Shephard, W.~Helou, X.~Bonnin, K.~Schmid, and V.~Bobkov, ``Rf-specific
  tungsten erosion and global transport in iter under neon seeding,'' 2026.

\bibitem{Beers:2021}
C.~J. Beers, C.~Lau, J.~Rapp, T.~R. Younkin, T.~M. Biewer, T.~Bigelow, J.~F.
  Caneses, J.~B.~O. Caughman, D.~L. Green, I.~Meyer, H., J.~R. Myra, and S.~J.
  Zinkle, ``{RF sheath induced sputtering on Proto-MPEX part 2: Impurity
  transport modeling and experimental comparison},'' {\em Physics of Plasmas},
  vol.~28, p.~103508, 10 2021.

\bibitem{Angot2014Penalty}
P.~Angot, T.~Auphan, and O.~Guès, ``An optimal penalty method for a hyperbolic
  system modeling the edge plasma transport in a tokamak,'' {\em Journal of
  Computational Physics}, vol.~261, pp.~1--22, 2014.

\bibitem{reiter2000data}
D.~Reiter {\em et~al.}, ``The data file amjuel: additional atomic and molecular
  data for eirene,'' {\em Forschungszentrum Juelich GmbH}, vol.~52425, 2000.

\bibitem{kafle:2018}
N.~Kafle, L.~W. Owen, J.~F. Caneses, T.~M. Biewer, J.~B.~O. Caughman, D.~C.
  Donovan, R.~H. Goulding, and J.~Rapp, ``Plasma flow measurements in the
  prototype-material plasma exposure experiment (proto-mpex) and comparison
  with b2.5-eirene modeling,'' {\em Physics of Plasmas}, vol.~25, p.~052508, 05
  2018.

\bibitem{Stangeby2000}
P.~C. Stangeby, {\em The Plasma Boundary of Magnetic Fusion Devices}.
\newblock Plasma Physics Series, Institute of Physics Publishing, 2000.

\bibitem{myra2021tutorial}
J.~Myra, ``A tutorial on radio frequency sheath physics for magnetically
  confined fusion devices,'' {\em Journal of Plasma Physics}, vol.~87, no.~5,
  p.~905870504, 2021.

\bibitem{Colas_2005}
L.~Colas, S.~Heuraux, S.~Brémond, and G.~Bosia, ``Rf current distribution and
  topology of rf sheath potentials in front of icrf antennae,'' {\em Nuclear
  Fusion}, vol.~45, p.~767, jul 2005.

\bibitem{Diab_2026}
R.~Diab, L.~Colas, S.~Baek, N.~Fedorczak, B.~Guillermin, J.~Gunn, J.~Hillairet,
  C.~Johnson, E.~Lerche, G.~Urbanczyk, and the WEST~Team, ``Experimental
  investigation of icrf antenna operation and plasma-wall interaction in the
  regime of propagating slow waves in front of the antenna,'' {\em Nuclear
  Fusion}, vol.~66, p.~126020, sep 2026.

\bibitem{Reiter2005_EIRENE}
D.~Reiter, ``{The EIRENE Code User's Manual},'' kfa report, Forschungszentrum
  J{\"u}lich, 2005.

\bibitem{Stotler2007_DEGAS2}
D.~Stotler, C.~Karney, R.~Kanzleiter, and S.~Jaishankar, ``{User's Guide for
  DEGAS2 CVS}.'' \url{http://w3.pppl.gov/degas2/Doc/degas2_all.pdf}, 2007.
\newblock Revision 1.4.

\bibitem{BarnettDPP2026C1}
R.~Barnett, A.~Kumar, M.~Cianciosa, B.~Dudson, G.~Staebler, and J.~M. Park,
  ``Recreating target and dump plate heat flux maps in proto-lite using the 1d
  fluid plasma transport code c1,'' in {\em APS Division of Plasma Physics
  Meeting}, 2026.
\newblock Poster \#4; presenter: Rhea Barnett. Oak Ridge National Laboratory
  and Lawrence Livermore National Laboratory. Work supported by the US DOE FES
  under contract DE-AC05-00OR22725.

\bibitem{ArchibaldProtoLiteVAE}
R.~Archibald, A.~Kumar, C.~Hauck, W.~Tierens, G.~Staebler, J.~Caughman,
  G.~Dhamale, J.~Larson, T.~Biewer, and E.~Unterberg, ``Joint variational
  autoencoder modeling of plasma heat transport in the proto-lite experiment.''
  Manuscript to be submitted to Nuclear Fusion.

\end{thebibliography}
\end{document}